\documentclass[aps,prl,final,10pt,twocolumn,superscriptaddress,nofootinbib,longbibliography]{revtex4-2}

\usepackage[T1]{fontenc}
\usepackage[utf8]{inputenc}
\usepackage{amsmath,amssymb,bm}
\usepackage{graphicx}
\usepackage{array}[=2016-10-06]
\usepackage{microtype}
\usepackage[colorlinks=true,allcolors=blue]{hyperref}

\newcolumntype{P}[1]{>{\raggedright\arraybackslash}p{#1}}
\newcommand{\Adm}{A_a}
\newcommand{\mdm}{m_a}
\newcommand{\Mcor}{\mathcal M_{\rm Full}}
\newcommand{\Mauto}{\mathcal M_{\rm Auto}}
\newcommand{\Mnull}{\mathcal M_{\rm Null}}
\newcommand{\PhiDM}{\bm\Phi^a}
\newcommand{\CDM}{\bm C^a}
\newcommand{\FDM}{\bm F^a}
\DeclareMathOperator{\diag}{diag}

\begin{document}

\title{Searching for Ultralight Dark Matter \\ with Pulsar Timing Correlations as a Smoking Gun}

\author{Yonghao Liu}
\affiliation{Department of Physics and Jockey Club Institute for Advanced Study, The Hong Kong University of Science and Technology, Hong Kong S.A.R., China}

\author{Boris Goncharov}
\email{boris.goncharov@aei.mpg.de}
\affiliation{Max Planck Institute for Gravitational Physics (Albert Einstein Institute), 30167 Hannover, Germany}
\affiliation{Leibniz Universit\"at Hannover, 30167 Hannover, Germany}

\author{Tao Liu}
\email{taoliu@ust.hk}
\affiliation{Department of Physics and Jockey Club Institute for Advanced Study, The Hong Kong University of Science and Technology, Hong Kong S.A.R., China}

\author{Jing Ren}
\email{renjing@ihep.ac.cn}
\affiliation{Institute of High Energy Physics, Chinese Academy of Sciences, Beijing 100049, China}
\affiliation{Center for High Energy Physics, Peking University, Beijing 100871, China}

\author{Zu-Cheng Chen}
\affiliation{Department of Physics and Synergetic Innovation Center for Quantum Effects and Applications, Hunan Normal University, Changsha, Hunan 410081, China}
\affiliation{Institute of Interdisciplinary Studies, Hunan Normal University, Changsha, Hunan 410081, China}

\author{Shi Dai}
\affiliation{Australia Telescope National Facility, CSIRO, Space and Astronomy, PO Box 76, Epping, NSW 1710, Australia}

\author{Qing-Guo Huang}
\affiliation{ School of Fundamental Physics and Mathematical Sciences, Hangzhou Institute for Advanced Study, UCAS, Hangzhou 310024, China}
\affiliation{ School of Physical Sciences, University of Chinese Academy of Sciences, No. 19A Yuquan Road, Beijing 100049, China}
\affiliation{Institute of Theoretical Physics, Chinese Academy of Sciences, Beijing 100190, China}

\author{Ximeng Li}
\affiliation{Particle and Nuclear Physics Division, Tsung-Dao Lee Institute, Shanghai Jiao Tong University, Shanghai 201210, China}
\affiliation{Institute of High Energy Physics, Chinese Academy of Sciences, Beijing 100049, China}

\author{Jun-Chen Wang}
\affiliation{Department of Physics, The Hong Kong University of Science and Technology, Hong Kong S.A.R., China}

\author{Yu-Mei Wu}
\affiliation{Center for Gravitation and Cosmology, College of Physical Science and Technology, Yangzhou University, Yangzhou 225009, China}

\date{December 19, 2026}

\begin{abstract}

  We present the first dedicated search for pulsar auto- and cross-correlations induced by ultralight axion-like dark matter (ALDM) in timing, using the third data release of the Parkes Pulsar Timing Array (PTA) program. Pulsar correlations capture the spatial and temporal coherence of the macroscopic ALDM wave field, offering a powerful diagnostic to separate genuine signals from noise. We validate our new methodology with mock analysis. For the Parkes data, we find no evidence of ALDM correlations and establish limits which begin to exclude ALDM as the entirety of the local dark matter at 95\% credibility for the low mass regime.

\end{abstract}

\maketitle

\textit{Introduction}---Axion-like dark matter (ALDM) ranks among the foremost candidates for dark matter. While the axion was originally proposed to address the strong charge-parity problem in quantum chromodynamics, many particle physics models such as string theory's axiverse~\cite{Svrcek:2006yi,Arvanitaki:2009fg} predict axion-like particles. For masses $m_a \lesssim 10$\,eV (see~\cite{Hui:2021tkt}), the ALDM de Broglie wavelength greatly exceeds its mean inter-particle separation, forming a coherent condensate. Ultralight ALDM, with $m_a \lesssim 10^{-18}$\,eV~\cite{Marsh:2015xka}, is distinguished by its pronounced wave-like behavior on astronomical scales. In particular, the scenario with $m_a \sim 10^{-22}$\,eV, commonly termed ``fuzzy dark matter'' ~\cite{Hu:2000ke,hui2017ultralight}, has garnered attention as a possible remedy for small-scale structure problems in astronomy~\cite{weinberg2015cold,Hu:2000ke,hui2017ultralight}.

Over the past decade, researchers have leveraged observational tools across multiple scales and redshifts in astronomy to constrain ultralight ALDM. Many of them however remain debated to varying degrees. The Lyman-$\alpha$ forest is such an example~\cite{Kobayashi:2017jcf}. Despite its strong limits on the ALDM mass, this method is often thought to be plagued by baryonic feedback and intergalactic medium modeling~\cite{Ferreira:2020fam}. Furthermore, constraints from 10 Gyr time-integral dynamical heating effects in dwarf galaxies, where granule fluctuations induce structural and kinematic distortions~\cite{Dalal:2022rmp}, have recently been questioned because environmental factors such as host tidal forces may heavily suppress these signatures~\cite{Yang:2025bae,Eberhardt:2025lbx}. Conversely, some strong lensing observations provide support for ultralight ALDM through its perturbation to the lensing potential~\cite{Amruth:2023xqj,Broadhurst:2024ggk}, although these results may suffer from uncertainties in the lens mass model and substructure contributions. These compounding uncertainties yield highly conflicting interpretations of data, establishing an urgent need to diversify probes to achieve robust, model‑agnostic constraints on ALDM parameters.

In the Milky Way (MW), ultralight ALDM affects the arrival times of pulsar pulses~\cite{Khmelnitsky:2013lxt} through its gravitational perturbation to the Galactic spacetime metric. Owing to the macroscopic wave nature of ultralight ALDM, these signals exhibit spatiotemporal correlations on astronomical scales. The leading Pulsar-Timing-Array (PTA) collaborations including the Parkes PTA (PPTA)~\cite{Porayko:2018sfa}, NANOGrav~\cite{NANOGrav:2023hvm} and the European PTA (EPTA)~\cite{EuropeanPulsarTimingArray:2023egv} have constrained the local energy density of ALDM in the Galactic halo. However, as pointed out in~\cite{Luu:2023rgg}, these studies (including the more recent PPTA and EPTA analyses~\cite{Hu2026}) have not fully exploited the ALDM-induced pulsar correlations as signal identifiers. Since the two-point correlation function directly encodes the physical coherence of the ALDM wave field, using it as a smoking-gun signature in PTA analyses is essential for identifying the nature of potential signals~\cite{Luu:2023rgg}. The ALDM can also induce additional effects on the timing signal, either in extensions of General Relativity~\cite{Smarra:2024kvv} or through their direct couplings to ordinary matter~\cite{Kaplan:2022lmz}, via its influence on pulsars or reference clocks. In this Letter, however, we focus exclusively on the standard, minimally coupled ALDM scenario.

Complementary to gravitational timing effects, the ALDM Chern-Simons coupling to the electromagnetic field along pulsar sight lines results in position angle (PA) perturbations of linear polarization~\cite{Liu:2019brz}. Motivated by this effect, the Pulsar Polarization Array (PPA) method was developed~\cite{Liu:2021zlt}, and quickly applied to generate its first constraints on the ultralight ALDM Chern-Simons coupling, using the polarization data of millisecond pulsars (MSPs) from PPTA~\cite{Xue2024PPA}, and of regular pulsars monitored in MeerKAT's Thousand Pulsar Array Program~\cite{Sarkis:2026jca,Yuwen:2026zjk}. Pulsar correlations, especially the cross-terms, have thus been established as a key means to identify genuine ultralight ALDM signals, both gravitational~\cite{Luu:2023rgg} and non-gravitational~\cite{Liu:2021zlt}, with pulsar arrays (for a discussion of the synergy between timing and polarization signals, see~\cite{Li2025}).

In this Letter, we present the first dedicated search for the pulsar auto- and cross-correlations induced by ultralight ALDM in timing. We begin by demonstrating our method and analysis pipeline with mock data. After that, we proceed to searching for pulsar-correlated ALDM signals in the third data release (DR3) of PPTA~\cite{Zic2023}.

\textit{Signal Model}---Virialized ALDM halos form as a random superposition of numerous particle waves and are inherently stochastic. Approximately, their profile can be described as~\cite{Foster:2017hbq,Centers:2019dyn,Foster:2020fln,Nakatsuka:2022gaf}:
\begin{eqnarray}\label{eq:axionf}
  a(\bm x,t) \approx \frac{\sqrt{\rho(\bm x)}}{m_a}\sum_{\bm v\in\Omega}C_{\bm v}\cos[m_a(t-\bm v\cdot\bm x)+\psi_{\bm v}] \, .
\end{eqnarray}
Here $C_{\bm v}$ is equal to $\alpha_{\bm v}\sqrt{f(\bm v)}(\Delta v)^{3/2}$ with $\bm v\in\Omega$ denoting lattice sites in phase space and $\Delta v$ being their spacing. Terms $\rho(\bm x)$ and $f(\bm v)$ represent halo energy density profile and particle velocity distribution. The ALDM stochastic nature is manifested as a random amplitude $\alpha_{\bm v}\in(0,+\infty)$ and phase $\psi_{\bm v}$, which follow a Rayleigh distribution $p(\alpha_{\bm v})=\alpha_{\bm v} e^{-\alpha_{\bm v}^2/2}$ and a uniform distribution, respectively. The ALDM coherence time and length are given by $\tau_c\sim \frac{2}{m_a v_0^2}$ and $\ell_c\sim \frac{1}{m_a v_0}$, with $v_0 \sim \mathcal O(10^{-3})$ the MW halo virial velocity. For the mass range considered below, $\tau_c$ is much longer than the observation time span, so we adopt a monochromatic approximation $\omega\approx m_a$ in Eq.~(\ref{eq:axionf}); $\ell_c$, essentially the ALDM de Broglie wavelength, varies appreciably across a range of astronomical scales.

The ALDM halo perturbs the Galactic metric~\cite{Khmelnitsky:2013lxt}, inducing a residual in pulsar timing, {\it i.e.}, delays or advances in pulse arrival times (TOAs):
\begin{align}
  \label{eq:signal}
  \Delta t^a_p(t) &= \frac{\pi G}{2m_a^2}\Big[ \dot{a}(\bm x_p,t-d_p)a(\bm x_p,t-d_p) \nonumber\\
  &\qquad -\dot{a}(\bm x_e,t)a(\bm x_e,t)\Big]\, ,
\end{align}
where $d_p = |\bm x_p - \bm x_e|$ denotes the distance from pulsar $p$ to Earth, with $\bm x_p$ and $\bm x_e$ being pulsar and Earth's spatial position. This effect is determined by one ``pulsar ($p$)'' term and one ``Earth ($e$)'' term, similar to that caused by the SGWB~\cite{hellings1983upper}. Because of the macroscopic wave nature of ultralight ALDM, the induced timing residuals correlate across pulsars, constituting a unique and robust smoking-gun signature for its detection~\cite{Luu:2023rgg}. For the signal residual time series $\{\Delta t_{p,n}^a\}$, with $p$ indexing the PTA pulsars and $n$ the observation epochs, the two-point correlation functions, first derived in~\cite{Luu:2023rgg}, are given by
\begin{align}
  \label{eq:Dtcorr2}
  \bigl\langle \Delta t_{p,n}^{a}&\Delta t_{q,m}^{a} \bigr\rangle = \frac{\pi^2 G^2}{4m_a^{6}}\Big\{ \rho_e^2\cos\bigl[2m_a\Delta t_{p,n;q,m}\bigr]\\
  &\qquad +\rho_p\rho_q\cos\bigl[2m_a(\Delta t_{p,n;q,m}-d_{pq})\bigr] g(y_{pq}) \nonumber\\
  &\qquad -\rho_e\rho_p\cos\bigl[2m_a(\Delta t_{p,n;q,m}-d_p)\bigr] g(y_{ep}) \nonumber\\
  &\qquad -\rho_e\rho_q\cos\bigl[2m_a(\Delta t_{p,n;q,m}+d_q)\bigr] g(y_{qe}) \Big\}\, , \nonumber
\end{align}
where $\Delta t_{p,n;q,m} = t_{p,n}-t_{q,m}$, $d_{pq} = d_p-d_q$, and $y_{pq} = |\bm{x}_{p}-\bm{x}_{q}|/\ell_c$ and $y_{ep,qe} = |\bm{x}_{p,q}-\bm{x}_{e}|/\ell_c$. $g(x)$ equals $\operatorname{sinc}^2 x$ for an isotropic delta-function velocity distribution~\cite{Luu:2023rgg}, and $e^{-x^2/2}$ for an isotropic Gaussian halo profile~\cite{Li2025,Boddy:2025oxn}. The pulsar auto- and cross-correlations are encoded into the cases of $p=q$ and $p\neq q$ respectively. As most PTA pulsars are nearby, we can assume a universal ALDM halo density $\rho_e = \rho_p = \rho_q \equiv \rho_a$ for simplicity. Then the magnitudes of all four terms are characterized by the square of $A_a \equiv\pi G\rho_a/(2m_a^3)$.

The four terms in Eq.~(\ref{eq:Dtcorr2}) arise from different pairings of the pulsar and Earth terms of Eq.~(\ref{eq:signal}): Earth-Earth, pulsar-pulsar, pulsar-Earth and Earth-pulsar. For each of them, trigonometric factors explain temporal correlations of the ALDM signals, and $g(x)$ factors, being significant for $y_{pq,ep,qe} \lesssim 1$, account for their spatial correlations. This structure leads to a key difference from the nanohertz SGWB. The Hellings-Downs (HD) curve~\cite{hellings1983upper} as the SGWB smoking-gun signature originates entirely from the Earth-Earth term, since its spatial wavelength in the nanohertz band is much shorter than the pulsar-array length scales. For non-relativistic ALDM at the same oscillation frequency, however, the spatial or de Broglie wavelength is enhanced by a factor of $\sim 1/v_0 \approx \mathcal O(10^3)$, reaching hundreds of parsecs in the ``fuzzy DM'' mass regime (equivalently the nanohertz frequency band). Consequently, all four correlation terms could be accessible to PTAs and can play a crucial role in identifying genuine ALDM signals. At higher ALDM masses, the spatial correlations from the pulsar term are suppressed by the $g(x)$ factors, the Earth-Earth term however remains a robust channel for pulsar cross-correlation searches.

\textit{Methodology}---The PTA search for ALDM, with pulsar auto- and cross-correlations, is performed as follows. The measured pulse TOAs $\bm t_{\rm obs}$ are compared against the deterministic timing-model prediction $\bm t^{\rm TM}$ at fixed reference best-fit parameters $\hat{\bm\xi}$. The difference defines the residuals in data $\Delta\bm t\equiv\bm t_{\rm obs}-\bm t^{\rm TM}(\hat{\bm\xi})$. Linearizing $\bm t^{\rm TM}=\bm t^{\rm TM}(\hat{\bm\xi})+\bm M\bm\epsilon$, we express the residuals as
\begin{equation}
  \Delta \bm t = \bm M\bm\epsilon+\Delta\bm t^d +\Delta \bm t^{n} + \Delta \bm t^{\text{GW}} + \Delta \bm t^a \, .
\end{equation}
Here $\bm M=\partial\bm t^{\rm TM}/\partial\bm\xi|_{\hat{\bm\xi}}$ is the timing-model design matrix, with $\bm\epsilon=\bm\xi-\hat{\bm\xi}$, and $\Delta\bm t^d$ denotes additional deterministic timing disturbances, such as transient chromatic dips and the mean solar-wind dispersion delay. Term $\Delta\bm t^n$ contains measurement noise and pulsar-specific stochastic processes described by the PPTA DR3 noise model~\cite{Reardon:2023zen}. The SGWB contribution is $\Delta\bm t^{\rm GW}$. We retain its HD cross-correlations in the principal mock data analyses. For the PPTA DR3 data, we retain only its auto-correlations in the analysis, as common uncorrelated red noise (CURN)~\cite{Goncharov:2022ktc}. The ALDM timing signal $\Delta \bm t^a$ is defined as in Eq.~(\ref{eq:signal}), but in vector form.

For time-correlated stochastic signals including ALDM, we use a reduced-rank representation similar to that for the timing model. In particular, we have $\Delta \bm t^a=\bm F^a \bm c^a$, where the matrix $\bm F^a = \mathrm{diag}\left(\ldots, \bm F_p^a, \ldots\right )$, with $\bm F_{p,n}^a = \left (\cos (2m_a t_{p,n}), \sin (2m_a t_{p,n})\right )$, and the coefficients $\bm c^a =\left (\ldots,\bm c_p^a,\ldots \right )^T$, with $\bm c_p^a =\left (c_{p,c}, c_{p,s}\right )$. With this representation, the time-domain covariance matrix $\bm C^a$, with entries $(\bm C^a)_{p,n;q,m} = \langle \Delta t_{p,n}^{a} \Delta t_{q,m}^{a} \rangle$, can be decomposed as $\bm C^a=\bm F^a \bm\Phi^a\bm F^{aT}$, where $\bm \Phi^a=\langle \bm c^a \bm c^{aT}\rangle$ is the coefficient covariance, which encodes the ALDM-induced spatial correlations. $\bm\Phi^a$ differs appreciably from $\bm\Phi^{\rm GW}$, its counterpart from the SGWB. $\bm\Phi^a_{pq}$ is approximately monochromatic and, as a manifestation of pulsar-term-related spatial correlations, contains off-diagonal entries between the cosine and sine frequency modes for $p\neq q$. In contrast, $\bm\Phi^{\rm GW}_{pq}$ is broad in frequency spectrum, and is diagonal with respect to the cosine and sine frequency modes for $p\neq q$, following the Earth-Earth term induced HD correlations.

\begin{figure}[t]
  \centering
  \includegraphics[width=\columnwidth]{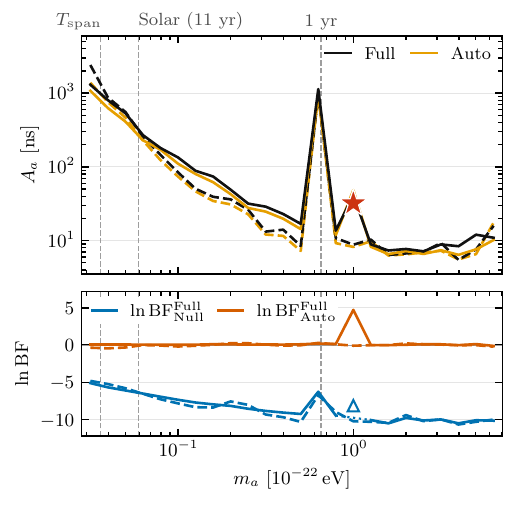}
  \caption{ALDM amplitude constraints from mock data ({\it top}) and Bayesian model comparison ({\it bottom}), incorporating pulsar timing correlations. For the dashed lines, the mock datasets are generated by including only the EFAC/EQUAD white noise and the HD-characterized SGWB, with the parameters derived from fitting the real data. For the solid lines, the mock data is prepared by injecting an ALDM signal into the same noise datasets at $\Adm=32\,{\rm ns}$ and $m_a=10^{-22}\,{\rm eV}$, a benchmark shown as the red star. The open triangle above the solid $\ln\mathrm{BF}^{\mathrm{Full}}_{\mathrm{Null}}$ curve is schematic, indicating a sharp peak at the relevant mass and a strong preference for the full-correlation signal model over the null model. In all analyses, a uniform prior of $ A_a/{\rm s} \in \mathcal U(10^{-14},10^{-4})$ is adopted for the signal and the HD covariance is implemented for the SGWB. For reference, the observation time span of $T_{\rm span}=18.1\,{\rm yr}$, the solar cycle of 11 years, and the Earth's orbital period of one year, where $m_a=\pi /T$, are shown as dashed vertical lines.}
  \label{fig:mock_scan}
\end{figure}

The ALDM timing signal is quadratic in the stochastic Gaussian ALDM field and hence non-Gaussian~\cite{Li2025}. Nevertheless, we can approximate it as a zero-mean Gaussian process characterized by the exact two-point covariance in Eq.~(\ref{eq:Dtcorr2}). This strategy captures the major spatiotemporal correlations in the signal without requiring higher-order statistics. For finite Gaussian priors on the linear coefficients of signal, analytical marginalization gives the TOA likelihood, with $\bm r\equiv\Delta\bm t- \bm \Delta t^d$~\cite{vanHaasteren:2008yh,NANOGrav:2016gwb},
\begin{equation}
  p(\bm t_{\rm obs} \mid\bm\theta_{\mathcal M}) =\frac{\exp[-\bm r^T\bm C^{-1}\bm r/2]} {\sqrt{(2\pi)^{N_e}\det\bm C}} \, .
  \label{eq:likelihood}
\end{equation}
Here $N_e$ is the total number of epochs or TOAs and $\bm C=\bm N+\bm T\bm B\bm T^T$, with $\bm N$ the uncorrelated white-noise covariance. The concatenated basis $\bm T=(\bm M,\bm F^s,\bm J,\bm F^a)$ contains timing-model, stochastic Fourier, ECORR epoch, and ALDM components; $\bm B$ is their coefficient covariance. The Fourier block $\bm F^s$ includes pulsar-specific red and chromatic processes and the SGWB. ECORR block $\bm J$ describes noise shared by TOAs within an observing epoch and independent between epochs. Timing-model offsets have flat priors, implemented as the infinite-variance limit of their block in $\bm B$, with the common parameter-independent normalization discarded. The inverse and determinant of the full covariance matrix $\bm C$ can be computed using the Woodbury matrix identity. Term $\bm\theta_{\mathcal M}$ in the likelihood represents the full set of noise and signal parameters, including the DR3 noise model parameters~\cite{Reardon:2023zen}, the per-pulsar distance $d_p$, the SGWB spectral amplitude and index, and the ALDM signal strength $A_a$ and mass $m_a$. Its subscript $\mathcal{M}$ specifies the signal model considered in the analysis.

We implement this likelihood in \textsc{enterprise}~\cite{Enterprise2019}, a package developed for PTA searches of the nanohertz SGWB, with the isotropic Gaussian halo model assumed. In particular, we adapt the code to account for the general structure of the ALDM covariance matrix \(\bm{\Phi}^a\), especially the transposition symmetry \({\bf \Phi}^a_{qp} = ({\bf \Phi}^a_{pq})^{\rm T}\). The generic setup in the public release of \textsc{enterprise} does not automatically support this feature of \({\bf \Phi}^a\). Unlike \(\bm{\Phi}^{\rm GW}\), the off-diagonal cosine-sine entries in the cross-pulsar blocks of \(\bm{\Phi}^a\) are generically nonzero, thereby requiring a modified matrix setup.

Using the adapted code, we infer the exclusion limits for each mass bin by sampling $\mdm$. We consider two signal models: the full-correlation signal model $\mathcal{M}_{\rm Full}$ where the ALDM auto- and cross-correlations are both accounted for ({\it i.e.}, all $p$ and $q$ terms are retained in Eq.~(\ref{eq:Dtcorr2})), and the auto-correlation-only signal model $\mathcal{M}_{\rm Auto}$ which retains only the ALDM auto-correlations ({\it i.e.}, $p=q$ is assumed in Eq.~(\ref{eq:Dtcorr2}))). In contrast, previous studies~\cite{Porayko:2018sfa,NANOGrav:2023hvm,EuropeanPulsarTimingArray:2023egv,Hu2026} did not consider the full profile of the stochastic ALDM field in Eq.~(\ref{eq:axionf}), either omitting the term $m_a\bm v\cdot\bm x$ or treating it as an independent uniform nuisance parameter, and thus fail to capture the ALDM wave features completely and accurately.

For identifying genuine signals, we introduce two Bayes factors: $\ln\mathrm{BF}^{\mathrm{Full}}_{\mathrm{Null}}$ and $\ln\mathrm{BF}^{\mathrm{Full}}_{\mathrm{Auto}}$, which compare the full-correlation signal model against a noise-only model (null-signal model) and the auto-correlation-only signal model, respectively. Thus, $\ln\mathrm{BF}^{\mathrm{Full}}_{\mathrm{Null}}$ examines the deviation of data from the null-signal model, whereas $\ln\mathrm{BF}^{\mathrm{Full}}_{\mathrm{Auto}}$ isolates the ALDM cross-correlations and assesses their significance in the data. We estimate both using product-space sampling~\cite{CarlinChib1995,Lodewyckx2011}. (See Supplementary Material (SM) at Sec.~\ref{sec:supp_implementation} for details of the methodology).

\begin{figure}[t]
  \centering
  \includegraphics[width=\columnwidth]{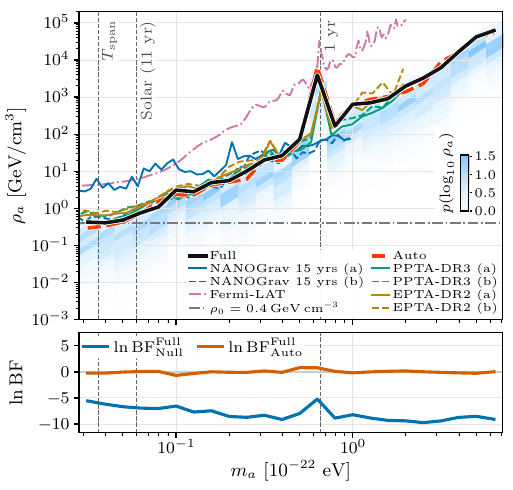}
  \caption{Local ALDM density constraints from PPTA DR3 data ({\it top}) and Bayesian model comparison ({\it bottom}), incorporating pulsar timing correlations. The {\it top} panel presents the 95\% upper limits for the full-correlation (black solid) and auto-correlation-only (red dashed) signal models. The blue shading shows the posterior of $\log_{10}\rho_a$. As a reference, the limits from NANOGrav 15 yr (blue)~\cite{NANOGrav:2023hvm}, PPTA DR3 (green) and EPTA DR2 (brown)~\cite{Hu2026}, and Fermi-LAT (purple)~\cite{Luu:2023rgg} are also shown, with (a) and (b) denoting ALDM scenarios with common and pulsar-specific field amplitudes, respectively. The horizontal line marks the canonical local halo density of $0.4\,{\rm GeV\,cm^{-3}}$. The {\it bottom} panel shows the $\ln\mathrm{BF}^{\mathrm{Full}}_{\mathrm{Null}}$ and $\ln\mathrm{BF}^{\mathrm{Full}}_{\mathrm{Auto}}$ curves from real data. In these analyses, a uniform prior of $ A_a/{\rm s} \in \mathcal U(10^{-14},10^{-4})$ is adopted for the signal and a CURN-type covariance is implemented for the SGWB. For EPTA DR2, we show the limits from Ref.~\cite{Hu2026} rather than the earlier Ref.~\cite{EuropeanPulsarTimingArray:2023egv} to maintain consistency with the uniform-prior convention; for NANOGrav 15 yr, we show the only available log-uniform-prior limits~\cite{NANOGrav:2023hvm}. }
  \label{fig:dr3_results}
\end{figure}

To validate this pipeline, we apply it to mock datasets generated using the \texttt{pta\_replicator} package~\cite{PTAReplicator}, following the geometry and observing cadence of the PPTA DR3 pulsars. These datasets include EFAC/EQUAD white noise, an SGWB with HD correlations, and an ALDM signal with $\Adm=32\,{\rm ns}$ at $m_a=10^{-22}\,{\rm eV}$, injected by sampling a Gaussian ALDM field. The PTA constraints and Bayes factors obtained from the mock datasets are shown in Fig.~\ref{fig:mock_scan}, where the SGWB HD correlations and the ALDM auto- or full-correlations are both implemented.

In the case with no signal injection, the exclusion limits and the Bayes factor curves both behave normally, except for a peak emerging in the exclusion limits at $m_a\sim(6-7)\times10^{-23}\,{\rm eV}$ (corresponding to an one-year period). This feature arises from a strong signal degeneracy with each pulsar's annual astrometric sky-position parameters in the timing model $\bm M\bm\epsilon$ which are marginalized over with flat infinite-variance priors. A large signal can survive in the likelihood, shifting $\ln\mathrm{BF}^{\mathrm{Full}}_{\mathrm{Null}}$ upward, and accordingly, the analysis loses sensitivity to $\mathcal{M}_{\rm Full}$ and $\mathcal{M}_{\rm Auto}$ identically at $1\,$yr$^{-1}$, leaving $\ln\mathrm{BF}^{\mathrm{Full}}_{\mathrm{Auto}}$ unperturbed.

With an ALDM injection, a second peak emerges in the exclusion limits at the signal mass. Unlike the previous case, both $\ln\mathrm{BF}^{\mathrm{Full}}_{\mathrm{Null}}$ and $\ln\mathrm{BF}^{\mathrm{Full}}_{\mathrm{Auto}}$ show a peak at the same mass, providing strong support for interpreting the peak in the exclusion limits as an ALDM signal. We note that these Bayes factors are robust against the choice of signal priors, for identifying the genuine signal (see SM at Sec.~\ref{sec:supp_dr4} for details). This study demonstrates the effectiveness of using the Gaussian pipeline to search for the actual signals and underscores the importance of pulsar cross-correlations, in identifying the signal nature.

\textit{Results}---The PPTA DR3~\cite{Zic2023} contains data from 32 MSPs, spanning the period from 2004 to 2022. To reduce the computational cost while retaining the major information, we include only the 10 pulsars with the highest inverse-variance timing weights, which together account for $99.2\%$ of the total array weight (see the SM at Sec.~\ref{sec:supp_dr3} for details). We model the SGWB as CURN in the analysis, as including both the SGWB HD and the ALDM correlations requires prohibitive likelihood-evaluation time and memory. Mock-data tests with ALDM injections confirm that replacing the HD correlations with the CURN has negligible impact on the recovered posteriors for parameters, the upper limits on $A_a$, and Bayesian model comparisons (see SM at Sec.~\ref{sec:supp_validation} for details). Then the mass range $2.8\times 10^{-24}\,\mathrm{eV} \le m_a \le 7.1\times 10^{-22}\,\mathrm{eV}$ ($\log_{10}(m_a/\mathrm{eV}) \in [-23.55, -21.15]$) is scanned.

We present the 95\% posterior upper limits on the local ALDM halo density from the PPTA DR3 in Fig.~\ref{fig:dr3_results} for both auto-correlation-only and full-correlation signal models, with a uniform strength prior. These limits scale approximately with $m_a^3$ for the mass regime of fuzzy dark matter, as expected from the relation of $A_a \propto m_a^{-3}$. This trend gets modified at smaller masses, where the ALDM oscillation period exceeds the observation timespan, preventing full sampling of an oscillation cycle. These limits begin to exclude ALDM as the entirety of the local dark matter at 95\% credibility for the scanned low mass regime, thereby setting a new benchmark. We note that a log-uniform prior, weighting amplitude decades equally, can yield even stronger limits (see SM at Sec.~\ref{sec:supp_dr4} for details) but might be dependent on the assumed prior bounds.

We further assess the ALDM interpretation of the data by analyzing the Bayes factors $\ln\mathrm{BF}^{\mathrm{Full}}_{\mathrm{Null}}$ and $\ln\mathrm{BF}^{\mathrm{Full}}_{\mathrm{Auto}}$. In Fig.~\ref{fig:dr3_results}, $\ln\mathrm{BF}^{\mathrm{Full}}_{\mathrm{Null}}$ exhibits a small upward fluctuation at $m_a\sim(6-7)\times10^{-23}\,{\rm eV}$, aligned with a set of sharp peaks in the exclusion curves. This feature is anticipated by the previous mock data analysis and may also be driven by residual annual systematics such as solar wind and ephemeris errors. However, $\ln\mathrm{BF}^{\mathrm{Full}}_{\mathrm{Auto}}$, which specifically isolates the ALDM-induced pulsar cross-correlations, shows a null response, indicating no evidence for ALDM. This discussion firmly distinguishes the present study from previous ones: with the accurate information of the ALDM correlations, any potential signal becomes diagnosable, as the HD correlations does for the nanoHertz SGWB PTA detection.

\textit{Conclusion}---In this Letter, we have presented the first dedicated PTA analysis incorporating pulsar auto- and cross-correlations to search for ultralight ALDM, using data from PPTA DR3. To address this task, we adapted the \textsc{enterprise} package to target ALDM signals by restructuring its likelihood module and implementing the two-point correlation functions for ALDM-induced timing residuals. To validate the method and illustrate how a real ALDM signal would manifest in our analysis, we performed a test using mock data with injected signals. We recovered the simulated signal, identifying the ALDM-induced pulsar correlations with statistical significance. The PPTA DR3 analysis shows no evidence for ALDM signals, yielding new constraints on the local ALDM density. This study represents a new step toward exploring the PTA's potential for probing ultralight ALDM through the synergy of its MSPs.

We propose the following extensions of our study. First, building on the spatiotemporal correlation formalism and Bayesian Gaussian-process framework established in~\cite{Luu:2023rgg}, we can extend the present analysis from the Gaussian approximation to more general non-Gaussian contexts. Since ALDM-induced timing residuals are generically non-Gaussian, a more accurate statistical treatment would be scientifically valuable~\cite{Li2025} (see also the more recent work~\cite{Foster:2026mvs}). Second, we can search for ultralight ALDM by combining pulsar timing and polarization data. The ALDM timing and polarization signals are complementary: the former is gravitational, while the latter is non‑gravitational. By constructing a PPA‑PTA detector that correlates both sets of signals, the sensitivity of a pulsar array could be further enhanced~\cite{Li2025}. Finally, this methodology can be straightforwardly applied to probe other ultralight dark matter candidates, such as scalars~\cite{Kaplan:2022lmz}, dark photons, and even massive gravitons. We leave these possibilities to future work.

\begin{acknowledgments}
  We thank Xiaosong Hu and Xingjiang Zhu for their early-stage involvement in this research. J. R. is supported in part by the National Natural Science Foundation of China (Grant No. 12435005). Murriyang, CSIRO’s Parkes radio telescope, is part of the Australia Telescope National Facility (\url{https://ror.org/05qajvd42}) which is funded by the Australian Government for operation as a National Facility managed by CSIRO. We acknowledge the Wiradjuri people as the Traditional Owners of the Observatory site.

\end{acknowledgments}

\clearpage
\onecolumngrid
\pagestyle{plain}
\setcounter{secnumdepth}{1}
\setcounter{section}{0}
\setcounter{equation}{0}
\setcounter{figure}{0}
\setcounter{table}{0}
\renewcommand{\thesection}{S\arabic{section}}
\renewcommand{\theequation}{S\arabic{equation}}
\renewcommand{\thefigure}{S\arabic{figure}}
\renewcommand{\thetable}{S\arabic{table}}
\renewcommand{\theHsection}{S.\arabic{section}}
\renewcommand{\theHequation}{S.\arabic{equation}}
\renewcommand{\theHfigure}{S.\arabic{figure}}
\renewcommand{\theHtable}{S.\arabic{table}}

\begin{center}
  {\Large\bfseries Supplemental Materials \par}

\end{center}

This Supplemental Material makes precise the definitions and derivations compressed in the Letter. We present the implementation details of the ALDM Gaussian-process likelihood, and document the inference and validation procedures, as well as miscellaneous discussions. Throughout, $c=\hbar=1$ in physical expressions.

\section{Data Preparation}
\label{sec:supp_dr3}

In this study, we consider 10 out of 32 PPTA DR3 pulsars~\cite{Zic2023} to reduce the computational cost of the full noise model. We rank these pulsars by their inverse-variance timing weight:
\begin{equation}
  I_p = \sum_{i=1}^{N_p} \sigma_{p,i}^{-2} \, ,
  \label{eq:timing_information}
\end{equation}
where $\sigma_{p,i}$ denotes the uncertainty of the $i$th TOA $(i = 1,\dots,N_p)$ of pulsar $p$, and then select the top ten. For independent Gaussian measurement errors, $I_p$ also encodes the Fisher information for a constant timing offset with the remaining timing parameters fixed.

Pulsar distances are treated as free parameters in the analysis, with priors determined by the measurement methods. For most pulsars, their distances to the Earth have been measured with parallax (PX). We take the prior:
\begin{equation}
  p_{\rm PX}(d)\propto d^{-2}\exp\!\left[-\frac{(d^{-1}-\pi_x)^2} {2\sigma_{\pi_x}^2}\right], \qquad d>0 \, .
\end{equation}
for a PX measurement $(\pi_x,\sigma_{\pi_x})$ in milliarcseconds and a distance $d$ in kpc. When PX measurement is unavailable or insufficiently precise for a given pulsar (specifically $\sigma_{\pi_x}/\pi_x > 0.3$), we use its dispersion-measure (DM) estimate $d_{\rm DM}$ instead. The prior is defined as a plateau in this case, with Gaussian tails:
\begin{equation}
  p_{\rm DM}(d)\propto
  \begin{cases}
    \exp[-(d-0.8d_{\rm DM})^2/(2\sigma_d^2)],&0<d<0.8d_{\rm DM},\\
    1,&0.8d_{\rm DM}\le d\le1.2d_{\rm DM},\\
    \exp[-(d-1.2d_{\rm DM})^2/(2\sigma_d^2)],&d>1.2d_{\rm DM},
  \end{cases}
  \qquad \sigma_d=0.2d_{\rm DM} \, .
\end{equation}
For numerical stability, we truncate and normalize the prior on $d\geq0.1\,{\rm kpc}$ in both cases.

Basic information for the 10 benchmark pulsars is summarized in Table~\ref{tab:basics_of_10psrs}. These 10 pulsars account for $\sum_{p=1}^{10} I_p / \sum_{p=1}^{32} I_p = 0.992$ of the total 32-pulsar inverse-variance weight, indicating that most of the Fisher information for the chi-square fit is retained. We therefore expect that including the remaining 22 pulsars will not appreciably improve the exclusion limits shown in Fig.~\ref{fig:dr3_results}. However, it should also be recognized that additional pulsars may enhance the sampling of the signal's spatiotemporal correlations, and hence the PTA's capability to identify the nature of potential signals.

Among the 10 benchmark pulsars, J0437$-$4715~\cite{Deller2008} and J1939+2134~\cite{Ding2023} have distances from very long baseline interferometry (VLBI); J1909$-$3744, J1713+0747, J1744$-$1134, and J1600$-$3053 from solar-wind-refitted EPTA timing astrometry~\cite{Liu2025Astrometry}; and J2241$-$5236, J1125$-$6014, and J0125$-$2327 from MeerKAT timing astrometry~\cite{Shamohammadi2024}. The MeerKAT parallax of J1017$-$7156 has relatively low precision, so we instead use its YMW16 electron-density-model distance~\cite{Yao2017}.

\begin{table}[ht]
  \begin{center}
    \small
    \setlength{\tabcolsep}{4pt}
    \renewcommand{\arraystretch}{1.12}
    \begin{tabular}{|c|c|r|r|c|c|c|c|c|}
      \hline
      Rank & Pulsar & \shortstack{RA \\(deg)} & \shortstack{Dec\\(deg)} & \shortstack{$\sqrt{I_p}$\\($\mu{\rm s}^{-1}$)} & \shortstack{Distance $d$\\(kpc)} & \shortstack{Error $\sigma_d$\\(kpc)} & Prior & \shortstack{Refs for \\ distance} \\
      \colrule
      1 & J0437$-$4715 & 69.316 & $-47.253$ &1481& 0.156 & 0.001 & PX & \cite{Deller2008} \\
      2 & J1909$-$3744 & 287.448 & $-37.737$ &1016& 1.163 & 0.027 & PX & \cite{Liu2025Astrometry} \\
      3 &J2241$-$5236 & 340.425 & $-52.610$ &459& 1.099 & 0.072 & PX & \cite{Shamohammadi2024} \\
      4 & J1713+0747 & 258.456 & $+7.794$ &416& 1.205 & 0.029 & PX & \cite{Liu2025Astrometry} \\
      5 & J1939+2134 & 294.911 & $+21.583$ &415& 2.604 & 0.326 & PX & \cite{Ding2023} \\
      6 & J1744$-$1134 & 266.123 & $-11.582$ &229& 0.412 & 0.005 & PX & \cite{Liu2025Astrometry} \\
      7 & J1017$-$7156 & 154.464 & $-71.945$ &125& 1.807 & 0.361 & DM & \cite{Xue2024PPA,Yao2017} \\
      8 & J1125$-$6014 & 171.480 & $-60.235$ &90& 0.833 & 0.208 & PX & \cite{Shamohammadi2024} \\
      9 & J1600$-$3053 & 240.216 & $-30.897$ &89& 1.754 & 0.092 & PX & \cite{Liu2025Astrometry} \\
      10 & J0125$-$2327 & 21.254 & $-23.452$ &84& 1.190 & 0.156 & PX & \cite{Shamohammadi2024} \\
      \hline
    \end{tabular}
    \caption{Basic information for the 10 benchmark PPTA DR3 pulsars, ranked by total inverse-variance timing weight (see Eq.~(\ref{eq:timing_information})). ``RA'' and ``Dec'' denote right ascension and declination which are given in the J2000 equatorial frame. The distance and error are $d=1/\pi_x$ and $\sigma_d=\sigma_{\pi_x}/\pi_x^2$ for the PX method, and $d=d_{\rm DM}$ and $\sigma_d=0.2d_{\rm DM}$ for the DM method.}
    \label{tab:basics_of_10psrs}
  \end{center}
\end{table}

\begin{figure}[!htb]
  \centering
  \includegraphics[width=0.95\linewidth]{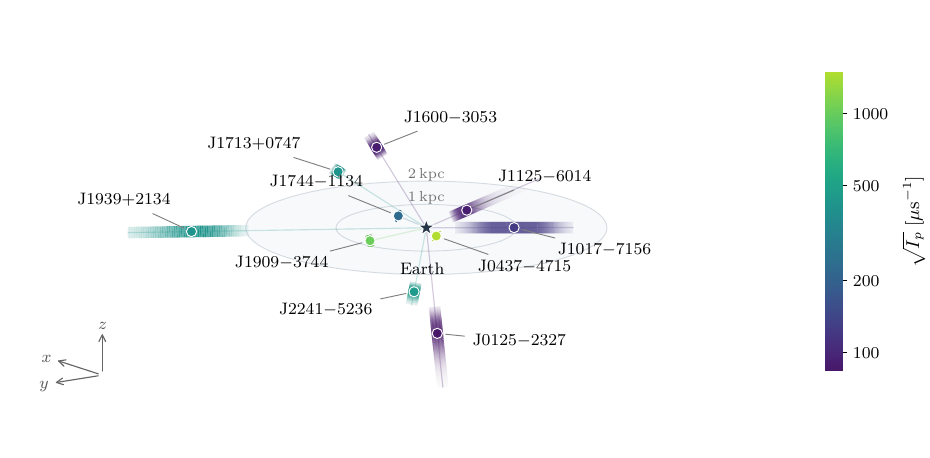}
  \caption{Geometry of the 10 benchmark PPTA DR3 pulsars in Earth-centered Galactic coordinates. The reference disk lies in the Galactic plane, with \(x\) pointing toward the Galactic center, \(y\) toward Galactic longitude \(90^\circ\), and \(z\) toward the north Galactic pole. Markers are placed at the medians of the distance priors, and radial segments span their central \(99\%\) intervals. The color encodes \(\sqrt{I_p}\) from Eq.~(\ref{eq:timing_information}) on a logarithmic scale, with the opacity proportional to each prior density divided by its maximum.}
\end{figure}

\section{Package Implementation}
\label{sec:supp_implementation}

We evaluate the Gaussian-process (GP) likelihood using a basis representation of all linear timing contributions. This approach can improve the numerical stability of the covariance-matrix inversion, a challenging task owing to the high dimensionality and block structure of the matrix, and is adopted in \textsc{enterprise}~\cite{Enterprise2019}.

Specifically, we represent the total covariance as
\begin{equation}
  \bm C =\bm N+\bm T\bm B\bm T^T,
\end{equation}
for finite Gaussian coefficient priors. Here $\bm N$ is the diagonal covariance of uncorrelated white noise, and
\begin{equation}
  \bm T \equiv(\bm T_1,\bm T_2,\ldots) \, , \qquad \bm B \equiv\diag(\bm B_1,\bm B_2,\ldots)\,
\end{equation}
are design matrix and coefficient covariance. $\bm T$ and $\bm B $ collect blocks from a variety of independent GP sources, with
\begin{equation}
  \bm r_j=\bm T_j\bm b_j,\qquad \bm B_j=\langle\bm b_j\bm b_j^T\rangle \,
\end{equation}
for each of them. Here the design matrix $\bm T_j$ has rows corresponding to observation epochs and columns to physical features or modes; the vector $\bm b_j$ denotes decomposition coefficients of the data $\bm r_j$ in the basis set by the design matrix; and the coefficient covariance $\bm B_j$ encodes the correlations across the physical modes and the observation epochs. We now derive the particular basis and coefficient covariance appropriate to the ALDM signal from its underlying field.

\subsection{ALDM-induced Timing Residuals}

In the monochromatic approximation (see Eq.~(\ref{eq:axionf})), the stochastic ALDM field at each endpoint $i=e,p$ of the sight line to a pulsar can be written as
\begin{equation}
  a(\bm x_i,t)=A_i\cos(\mdm t)+B_i\sin(\mdm t)\, ,
  \label{eq:supp_field_quadratures}
\end{equation}
where the coefficients
\begin{equation}
  A_i=\frac{\sqrt{\rho_a}}{\mdm}\sum_{\bm v\in\Omega}C_{\bm v}\cos\vartheta_{\bm v,i}\, , \qquad B_i=-\frac{\sqrt{\rho_a}}{\mdm}\sum_{\bm v\in\Omega}C_{\bm v}\sin\vartheta_{\bm v,i}\, ,
  \label{eq:supp_field_coefficients}
\end{equation}
are time-independent, with $C_{\bm v}=\alpha_{\bm v}\sqrt{f(\bm v)}(\Delta v)^{3/2}$ and $\vartheta_{\bm v,i}=-\mdm\bm v\cdot\bm x_i+\psi_{\bm v}$. $\alpha_{\bm v}$ and $\psi_{\bm v}$ are amplitude and phase parameters characterizing the stochastic nature of the ALDM field, following a Rayleigh distribution and a uniform distribution, respectively. The halo density is assumed to be homogeneous, with $\rho_e=\rho_p=\rho_a$. Differentiating Eq.~(\ref{eq:supp_field_quadratures}) gives $\dot a_i(t)a_i(t)=\mdm[U_i\cos(2\mdm t)+V_i\sin(2\mdm t)]$, with $U_i=A_iB_i$ and $V_i=(B_i^2-A_i^2)/2$. By substituting it into Eq.~(\ref{eq:signal}) and expanding the retarded pulsar term, we obtain
\begin{equation}
  \Delta t_p^a(t)=c_{p,c}\cos(2m_a t)+c_{p,s}\sin(2m_a t) \, ,
\end{equation}
where
\begin{equation}
  c_{p,c}=\frac{\pi G}{2\mdm}\left[U_p\cos (2m_a d_p)-V_p\sin (2m_a d_p) -U_e\right] \, , \qquad c_{p,s}=\frac{\pi G}{2\mdm}\left[U_p\sin(2m_a d_p)+V_p\cos(2m_a d_p)-V_e\right] \, .
\end{equation}
As $U_i$ and $V_i$ are quadratic in the Gaussian variables $A_i$ and $B_i$, the coefficients $c_{p,c}$ and $c_{p,s}$ are non-Gaussian.

For the $p$th pulsar with $N_p$ observation epochs, the ALDM-induced timing residuals can be decomposed as
\begin{equation}
  \Delta\bm t_p^a\equiv
  \begin{pmatrix}
    \Delta t_p^a(t_{p,1})\\ \vdots\\ \Delta t_p^a(t_{p,N_p})
  \end{pmatrix}
  =
  \underbrace{\begin{pmatrix}
    \cos(2 m_a t_{p,1})&\sin( 2 m_a t_{p,1})\\
    \vdots&\vdots\\
    \cos(2 m_a t_{p,N_p})&\sin( 2 m_a t_{p,N_p})
  \end{pmatrix}}_{\bm F_p^a}
  \underbrace{\begin{pmatrix}c_{p,c}\\c_{p,s}\end{pmatrix}}_{\bm c^a_p} \, .
\end{equation}
Here the matrix $\bm F_p^a$ has one row per epoch and two columns for oscillation modes, weighted by $c_{p,c}$ and $c_{p,s}$. We denote its basis as $\bm f_p^a(t)=(\cos 2m_a t,\sin 2m_a t)$. Then for $N_{\rm psr}$ pulsars, we have
\begin{equation}
  \Delta\bm t^a=\FDM\bm c^a \, ,
\end{equation}
with
\begin{equation}
  \FDM=\diag(\bm F_1^a,\ldots, \bm F_p^a ,\ldots, \bm F_{N_{\rm psr}}^a) \, , \qquad \bm c^a=(c_{1,c},c_{1,s},\ldots, c_{p,c}, c_{p,s}, \ldots, c_{N_{\rm psr},c},c_{N_{\rm psr},s})^T \, .
\end{equation}
Here $\FDM$ has dimensions of $\sum_p N_p \times 2N_{\rm psr}$, and $\bm c^a$ has a dimension of $2N_{\rm psr}$.

\subsection{ALDM Coefficient Covariance}

For any normalized isotropic velocity distribution $f(\bm v)=f(v)$, the angular average of $\cos[\mdm\bm v\cdot(\bm x_i-\bm x_j)]$ is $\operatorname{sinc}(y_{ij}v/v_0)$, where $y_{ij}=|\bm x_i-\bm x_j|/\ell_c$. After marginalizing the parameters $\alpha_{\bm v}$ and $\psi_{\bm v}$ in Eq.~(\ref{eq:supp_field_coefficients}) and integrating out $\bm v$, we then obtain~\cite{Li2025}
\begin{equation}
  \langle A_iA_j\rangle=\langle B_iB_j\rangle =\frac{\rho_a}{\mdm^2}\,\ h(y_{ij}) \, , \qquad \langle A_iB_j\rangle=0 \, , \qquad h(x)\equiv 4\pi\int_0^\infty dv\,v^2 f(v)\operatorname{sinc}\!\left(\frac{xv}{v_0}\right) \, ,
\end{equation}
and hence
\begin{equation}
  \langle U_iU_j\rangle=\langle V_iV_j\rangle =\frac{\rho_a^2}{\mdm^4}\,\ g(y_{ij}) \, , \qquad \langle U_iV_j\rangle =0 \, , \qquad g(x)\equiv h^2(x) \, ,
\end{equation}
where Wick's theorem has been applied. The spatial envelope $g(x)$ in Eq.~(\ref{eq:Dtcorr2}) and here is thus the square of the normalized field correlation, with $g(0)=1$. For an isotropic delta-function velocity distribution centered at $v_0$, we have $h(x)=\operatorname{sinc} x$ and $g(x)=\operatorname{sinc}^2 x$~\cite{Luu:2023rgg}, while an isotropic Gaussian velocity distribution $f(v)=(\pi v_0^2)^{-3/2}e^{-v^2/v_0^2}$ gives $h(x)=e^{-x^2/4}$ and $g(x)=e^{-x^2/2}$~\cite{Li2025,Boddy:2025oxn}.

The $2N_{\rm psr}\times2N_{\rm psr}$ coefficient covariance of the ALDM signal is then given by
\begin{equation}
  \PhiDM\equiv\langle\bm c^a\bm c^{a T}\rangle \, .
\end{equation}
The ALDM covariance matrix $\CDM=\FDM\PhiDM(\FDM)^T$ thus has entries
\begin{equation}
  (\CDM)_{pn,qm} =\bm f_p^a(t_{p,n})(\PhiDM)_{pq}\big[\bm f_q^a(t_{q,m})\big]^T \, ,
\end{equation}
where the $2\times2$ block
\begin{equation}
  (\bm\Phi^a)_{pq} =\langle\bm c^a_p\bm c_q^{aT}\rangle =
  \begin{pmatrix}
    \Phi^a_{pq,cc}&\Phi^a_{pq,cs}\\
    \Phi^a_{pq,sc}&\Phi^a_{pq,ss}
  \end{pmatrix}
\end{equation}
with
\begin{align}
  &\Phi^a_{pq,ss}=\Phi^a_{pq,cc} = A_a^2\left[1+ g(y_{pq}) \cos(2m_a d_{pq}) - g(y_{ep}) \cos(2m_a d_p)- g(y_{qe}) \cos(2m_a d_q)\right] \, , \\
  &\Phi^a_{pq,cs}=-\Phi^a_{pq,sc} = A_a^2\left[- g(y_{pq}) \sin(2m_a d_{pq}) + g(y_{ep}) \sin(2m_a d_p)- g(y_{qe}) \sin(2m_a d_q)\right] \, .
\end{align}
The matrix $(\bm\Phi^a)$ is symmetric, with $(\PhiDM)_{qp}=(\PhiDM)_{pq}^{T}$, and the terms of each entry encode the Earth-Earth, Pulsar-Pulsar, Earth-Pulsar, and Pulsar-Earth correlations arising from the spatial coherence of the ALDM field or the retarded phase of pulsar light (for $\Phi^a_{pq,cs}$ and $\Phi^a_{pq,sc}$, the Earth-Earth correlation does not contribute).

\begin{figure}[!htbp]
  \centering
  \includegraphics[width=\textwidth]{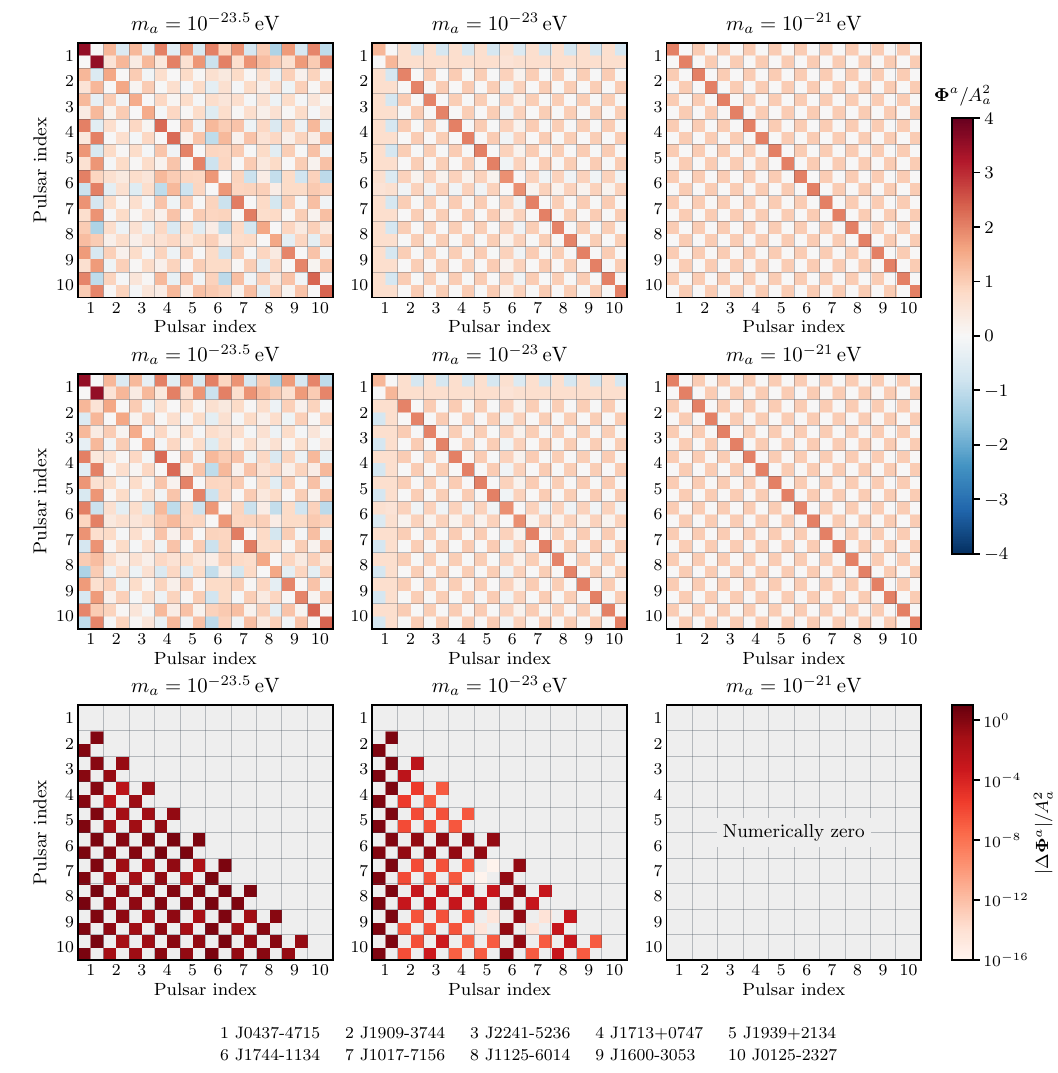}
  \caption{$\PhiDM/\Adm^2$ for the 10 benchmark pulsars of PPTA DR3, before (\textit{top}) and after (\textit{middle}) restoring $(\PhiDM)_{qp}=(\PhiDM)_{pq}^{T}$, as well as their difference $|\Delta \PhiDM/\Adm^2|$ (\textit{bottom}). Each pulsar occupies two adjacent rows and columns, ordered as cosine and sine modes.}
  \label{fig:supp_phi_transpose}
\end{figure}

In the public \textsc{enterprise} v3.5.0 source~\cite{EnterpriseSource350}, the generic common-signal assembler assumes each $2\times 2$ cross-pulsar block ${\bf \Phi}_{pq}$ is itself symmetric (valid for SGWB/HD where sine-cosine cross-terms vanish) and copies ${\bf \Phi}_{pq}$ directly into the $(q,p)$ block without transposing it, thereby breaking the symmetry of the global prior covariance $\PhiDM$ and causing inversion failures at low $m_a$. We fix this in our implementation, and in Fig.~\ref{fig:supp_phi_transpose} demonstrate its impacts for the signal coefficient covariance of 10 benchmark pulsars as $|\Delta \PhiDM/\Adm^2|$. Here $\Delta \PhiDM$ represents the difference of $\PhiDM$ before and after restoring $(\PhiDM)_{qp}=(\PhiDM)_{pq}^{T}$. Numerically, the corrections occur to the cosine-sine-mode correlations between two pulsars. They can be significant, especially for the low mass regime. As $\mdm$ increases, the coherence length $\ell_c$ decreases, gradually suppressing the magnitude of these correlations via the $g(x)$ factor. Notably, restoring this transpose condition also removes numerical instability emerging in our calculations of the covariance matrix inversion.

\subsection{Likelihood construction}

The likelihood is a function of the measured TOAs, namely $\bm t_{\rm obs}$, expressed through residuals relative to a fixed reference timing model. As in the Letter, we have the linearized model for the residuals
\begin{equation}
  \Delta\bm t=\bm t_{\rm obs}-\bm t^{\rm TM}(\hat{\bm\xi})= \bm M\bm\epsilon+\bm n +\bm F^s \bm c^s +\bm J\bm j+\FDM\bm c^a +\bm \Delta t^d \, .
\end{equation}
Here $\bm M$ is the derivative of the timing prediction $\bm t^{\rm TM}(\bm\xi)$, evaluated at fixed reference best-fit parameters $\hat{\bm\xi}$, with $\bm\epsilon=\bm\xi-\hat{\bm\xi}$. The vector $\bm n\sim\mathcal N(0,\bm N)$ contains uncorrelated white observation noise, including EFAC and EQUAD uncertainty corrections. The stochastic Fourier term $\bm F^s\bm c^s$ denotes pulsar-specific red and chromatic processes and the SGWB, namely $\bm F^s\bm c^s=\bm F_{\rm int}\bm c_{\rm int}+\bm F_{\rm GW}\bm c_{\rm GW}$. The epoch design matrix $\bm J$ assigns the same ECORR coefficient in $\bm j$ to TOAs sharing an observing epoch and noise system, with independent coefficients between epochs. The ALDM contribution $\bm F^a\bm c^a$ has been derived above. Thus $\bm n$ is only part of the Letter's $\Delta\bm t^n$: explicitly, $\Delta\bm t^n=\bm n+\bm F_{\rm int}\bm c_{\rm int}+\bm J\bm j$, whereas $\Delta\bm t^{\rm GW}=\bm F_{\rm GW}\bm c_{\rm GW}$. The SGWB coefficient covariance retains HD cross-correlations or only auto-correlations (CURN), as specified for each analysis. Additional deterministic disturbances are represented by $\bm \Delta t^d (\bm\theta_{\mathcal M})$, which include the transient timing terms in the DR3 noise model. We write $\bm r=\Delta\bm t-\bm \Delta t^d$, with $\bm \Delta t^d=0$ when no such terms are included.

Collecting all linear coefficients gives $\bm T=(\bm M,\bm F^s,\bm J,\FDM)$, $\bm b=(\bm\epsilon^T,\bm c^{sT},\bm j^T,\bm c^{aT})^T$ and $\bm B=\diag(\bm\Lambda_{\rm TM},\bm\Phi^s,\bm E,\PhiDM)$, with $\bm\Phi^s=\langle\bm c^s\bm c^{sT}\rangle$ and $\bm E=\langle\bm j\bm j^T\rangle$. These blocks describe independent processes; correlations between pulsars within a process remain in its block. Following the Gaussian-process approximation adopted in the Letter, we assign a zero-mean Gaussian prior $c^a \sim N(0, {\bf \Phi}^a)$ to the ALDM coefficients. For finite $\bm\Lambda_{\rm TM}$, marginalizing $\bm b\sim\mathcal N(0,\bm B)$ in the conditional likelihood
\begin{equation}
  p(\bm t_{\rm obs}\mid\bm b,\bm\theta_{\mathcal M}) =\frac{\exp[-(\bm r-\bm T\bm b)^T\bm N^{-1}(\bm r-\bm T\bm b)/2]} {\sqrt{(2\pi)^{N_e}\det\bm N}}
\end{equation}
gives Eq.~(\ref{eq:likelihood}) of the Letter, with $N_e$ the total number of epochs or TOAs and
\begin{equation}
  \bm C=\bm N+\bm T\bm B\bm T^T \, .
\end{equation}
The Woodbury identity gives
\begin{align}
  \bm C^{-1} &=\bm N^{-1}-\bm N^{-1}\bm T \left(\bm B^{-1}+\bm T^T\bm N^{-1}\bm T\right)^{-1} \bm T^T\bm N^{-1} \, ,
\end{align}
with the corresponding determinant
\begin{equation}
  \det\bm C=\det\bm N\det\bm B\det(\bm B^{-1}+\bm T^T\bm N^{-1}\bm T) \, .
\end{equation}
These expressions apply directly to nonsingular coefficient covariances. A zero-variance block is omitted, while a singular positive-semidefinite block can be represented on its nonzero eigenspace.

Timing-model offsets are marginalized with flat priors rather than finite Gaussian priors~\cite{NANOGrav:2016gwb,NANOGrav:2023icp}. This is the limit $\bm\Lambda_{\rm TM}=\lambda^2\bm I$, $\lambda\to\infty$, after removing the parameter-independent Gaussian prior normalization. To state the finite result explicitly, we let
\begin{equation}
  \bm C_0=\bm N+\bm F^s \bm\Phi^s (\bm F^s)^T+\bm J\bm E\bm J^T+\FDM\PhiDM(\FDM)^T, \qquad \bm H=\bm M^T\bm C_0^{-1}\bm M.
\end{equation}
For $n_{\rm TM}$ independent timing-model columns, integration over $\bm\epsilon$ yields
\begin{equation}
  p(\bm t_{\rm obs}\mid\bm\theta_{\mathcal M}) \propto\frac{\exp[-\bm r^T\bm P\bm r/2]} {\sqrt{(2\pi)^{N_e-n_{\rm TM}}\det\bm C_0\det\bm H}} \, , \qquad \bm P=\bm C_0^{-1}-\bm C_0^{-1}\bm M\bm H^{-1}\bm M^T\bm C_0^{-1} \, .
\end{equation}
The proportionality constant is the arbitrary density of the common flat timing-model prior and cancels in comparisons of ALDM hypotheses with the same timing model. Thus the TOAs are the observations, while $\Delta\bm t$ is their representation relative to a reference prediction; timing-model uncertainty remains in the likelihood through marginalization.

\begin{table*}[t]
  \footnotesize
  \begin{ruledtabular}
    \begin{tabular}{P{0.16\textwidth}P{0.17\textwidth}P{0.24\textwidth}P{0.31\textwidth}}
      Likelihood component & Parameters & Priors or fixed values & Comments \\
      \colrule
      \multicolumn{4}{l}{\textit{Pulsar-specific stochastic DR3 noise}} \\
      \hline
      White measurement noise & $\mathrm{EFAC},\mathrm{EQUAD},$\newline $\mathrm{ECORR}$ & Fixed to the PPTA DR3 single-pulsar maximum-likelihood values~\cite{Reardon:2023zen} & EFAC rescales TOA measurement uncertainties, EQUAD adds white variance, and ECORR adds same-epoch jitter covariance. \\
      Achromatic red noise & $\log_{10}A_{\rm RN},\ \gamma_{\rm RN}$ & $\mathcal U(-19,-12),\ \mathcal U(0,7)$ & One GP per pulsar, modeling radio-frequency-independent low-frequency timing noise with $f_{\max}\simeq(240\,{\rm day})^{-1}$. \\
      Dispersion measure & $\log_{10}A_{\rm DM},\ \gamma_{\rm DM}$ & $\mathcal U(-19,-12),\ \mathcal U(0,7)$ & One chromatic ($\nu^{-2}$) GP per pulsar, modeling electron-column-density variations with $f_{\max}\simeq(60\,{\rm day})^{-1}$. \\
      Additional chromatic process & $\log_{10}A_{\rm C},\ \gamma_{\rm C}$ & $\mathcal U(-19,-12),\ \mathcal U(0,7)$ & One chromatic ($\nu^{-4}$) GP per pulsar for J0437$-$4715, J1017$-$7156, J1600$-$3053, and J1939+2134. \\
      High-frequency achromatic process & $\log_{10}A_{\rm HFF},\ \gamma_{\rm HFF}$ & $\mathcal U(-19,-12),\ \mathcal U(0,7)$ & Extends the achromatic noise model to higher temporal frequencies for J0437$-$4715, J1017$-$7156, J1600$-$3053, J1713+0747, J1744$-$1134, and J1909$-$3744, with $f_{\max}\simeq(30\,{\rm day})^{-1}$. \\
      Radio-band-selected red noise & $\log_{10}A_{{\rm B},i},\ \gamma_{{\rm B},i}$ & $\mathcal U(-19,-12),\ \mathcal U(0,7)$ & Per-band red noise with $f_{\max}\simeq(60\,{\rm day})^{-1}$, with $i$ referring to low ($\nu\leq960\,{\rm MHz}$), mid ($960<\nu<2048\,{\rm MHz}$), or high ($\nu\geq2048\,{\rm MHz}$) observing bands: all three for J0437$-$4715, low-only for J1017$-$7156, J1600$-$3053, and J1939+2134. \\
      \colrule
      \multicolumn{4}{l}{\textit{Common-spectrum nuisance process}} \\
      \hline
      SGWB as common uncorrelated red noise & $\log_{10}A_{\rm CURN},\ \gamma_{\rm CURN}$ & $\mathcal U(-20,-6),\ \mathcal U(0,7)$ & One 30-mode power-law spectrum shared by all pulsars, but with independent realizations and zero cross-pulsar covariance. It absorbs SGWB-like common red noise power without imposing Hellings--Downs correlations. \\
      \colrule
      \multicolumn{4}{l}{\textit{ALDM signal}} \\
      \hline
      ALDM signal & $\log_{10}(\Adm/\mathrm{s})$ & $\mathcal U(-14,-4)$ & ALDM signal amplitude, with $\bm C^a\propto\Adm^2$. \\
      & $\log_{10}(\mdm/\mathrm{eV})$ & $\mathcal U(x_c-0.05,x_c+0.05)$ & Sets the oscillation frequency, pulsar-term phases, and coherence length. \\
      Pulsar distance (ALDM geometry) & $d_p$ & $p_{\rm PX}(d_p)$ or $p_{\rm DM}(d_p)$; $d_p\geq0.1\,\mathrm{kpc}$ & One distance per pulsar, controlling the pulsar-term phase and coherence (Table~\ref{tab:basics_of_10psrs}). \\
      ALDM hypothesis index & $n_{\rm model}\in\{0,1\}$ & $P(n_{\rm model}=0)=P(n_{\rm model}=1)=1/2$ & For Bayesian model selection. The competing models can be $\Mcor$, $\Mauto$, or $\Mnull$. \\
    \end{tabular}
  \end{ruledtabular}
  \caption{Major likelihood parameters and sampling priors for the ten-pulsar PPTA DR3 analysis. Here $\mathcal U(a,b)$ denotes a uniform prior between $a$ and $b$, and $x_c$ labels the center of a mass-scan window.}
  \label{tab:dr3_priors}
\end{table*}

The complete PTA covariance is assembled from white measurement noise, intrinsic red noise, dispersion-measure variations, other selected chromatic, band-dependent, and transient-event processes, a common red process, and the ALDM~\cite{Li2025}. In the present PPTA DR3 baseline, the EFAC, EQUAD, and ECORR coefficients are fixed to the maximum-likelihood values of the PPTA DR3 single-pulsar noise analysis, and we adopt Solar-system ephemeris DE440~\cite{Reardon:2023zen}. See Table~\ref{tab:dr3_priors} for the list of major sampled parameters and their associated processes.

\subsection{Sensitivity Inference}

In this Letter, we scan the DR3 exclusion limits over the ALDM mass range $\log_{10}(m_a/{\rm eV}) = -23.55$ to $-21.15$, which covers the fuzzy dark matter regime and is uniformly divided into 24 bins of width $0.1$ in $\log_{10}(m_a/{\rm eV})$. While a uniform prior of $A_a/{\rm s} \in \mathcal U(10^{-14},10^{-4})$ is adopted for the analysis presented in the main text, we conduct an analysis first using the log-uniform prior of $\log_{10}(A_a /\mathrm{s}) \in \mathcal U(-14,-4)$ and then recast the results including both exclusion limits and Bayes factors to the former case by applying a reweighting factor. These limits are finally converted to those for the local ALDM halo density using the relation
\begin{equation}
  \frac{\rho_a}{{\rm GeV\,cm}^{-3}} =\frac{\Adm}{5.33\times10^{-11}\,{\rm s}} \left(\frac{\mdm}{10^{-22}\,{\rm eV}}\right)^3.
\end{equation}
Such a strategy avoids sparse sampling in the weak-signal regime and could make the numerical results more stable.

Let us denote the original (log-uniform) and recast (uniform) priors as
\begin{equation}
  \pi_L(\theta)=\frac{1}{\theta \ln(\theta_{\max}/\theta_{\min})}, \qquad \pi_U(\theta)=\frac{1}{\theta_{\max}-\theta_{\min}},
\end{equation}
and define a weight (we use $\theta$ as an alias for $\Adm$):
\begin{equation}
  w(\theta) = \frac{\pi_U(\theta)}{\pi_L(\theta)} \, .
\end{equation}
The posteriors of $\theta$ can be related by
\begin{equation}
  p_U(\theta|\bm t_{\rm obs}) = \frac{Z_L}{Z_U} p_L(\theta|\bm t_{\rm obs})w(\theta)\, .
\end{equation}
Here $Z_L$ and $Z_U$ are the evidence for log-uniform and uniform priors.

The evidence, and therefore the Bayes factors, can also be conveniently recast. $Z_U$ and $Z_L$ are related by:
\begin{equation}
  Z_U = \int\mathrm{d}\theta\, p(\bm t_{\rm obs}|\theta)\pi_U(\theta) = Z_L\int\mathrm{d}\theta\, p_L(\theta|\bm t_{\rm obs})w(\theta) \, ,
  \label{eq:evidence1}
\end{equation}
where Bayes theorem $p_L(\theta|\bm t_{\rm obs}) = p (\bm t_{\rm obs}|\theta)\pi_L(\theta) / Z_L$ has been used to denote the log-uniform posterior, and the nuisance parameters in $p (\bm t_{\rm obs}|\theta)$ have been marginalized. Then by sampling the posterior $p_L(\theta|\bm t_{\rm obs})$ for $\tilde N$ times, the relation in Eq.~(\ref{eq:evidence1}) can be approximated as:
\begin{equation}
  Z_U \approx Z_L\frac{1}{\tilde N}\sum_{k=1}^{\tilde N} w(\theta_k) \, .
\end{equation}
Note that the posterior $p_L(\theta|\bm t_{\rm obs})$ and hence the reweighting factor
\begin{equation}
  R_{\mathcal M} = \frac{Z_U(\mathcal M)}{Z_L(\mathcal M)} \approx \frac{1}{\tilde N}\sum_{k=1}^{\tilde N} w(\theta_k)
\end{equation}
are signal-model-dependent. The Bayes factors are thus recast by
\begin{equation}
  \left(\ln\mathrm{BF}^{\mathcal M}_{\mathcal M'}\right)_U = \left(\ln\mathrm{BF}^{\mathcal M}_{\mathcal M'}\right)_L + \ln R_{\mathcal M} - \ln R_{\mathcal M'} \, .
\end{equation}
Here $\mathcal M$ and $\mathcal M'$ denote two models to compare. The three models relevant to this study include:
\begin{align}
  \Mcor &: \qquad (\PhiDM)_{pq}\ \text{retained for all }p \text{ and } q \, , \notag\\
  \Mauto &: \qquad (\PhiDM)_{pq}\ \text{retained for } p=q \text{ and equal to zero for } p\ne q \, , \notag\\
  \Mnull &: \qquad (\PhiDM)_{pq}\ \text{equal to zero for all }p \text{ and } q \, .
\end{align}
The null signal model contains noise only, and has a reweighting factor of $R_{\text{Null}}=1$. Changing a normalized prior on an absent parameter leaves its evidence unchanged. The normalized prior ratio is therefore required when converting the Bayes factor $\ln\mathrm{BF}^{\mathrm{Full}}_{\mathrm{Null}}$.

\section{Numerical Validation}
\label{sec:supp_validation}

\subsection{Mock $\ln {\rm BF}^{\rm Full}_{\rm Auto}$ in Statistics}

\begin{figure}[t]
  \centering
  \includegraphics[width=0.8\linewidth]{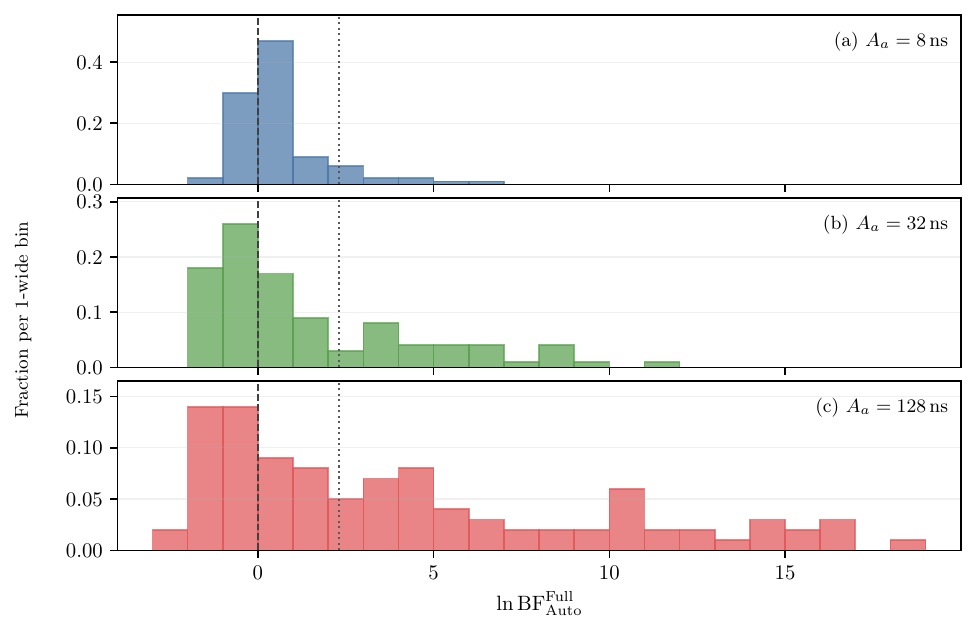}
  \caption{Statistical distributions of $\ln\mathrm{BF}^{\mathrm{Full}}_{\mathrm{Auto}}$ from mock data. For each panel, 100 independent samples are produced, following the geometry and cadence of the 10 benchmark PPTA DR3 pulsars; the signals are injected at $m_a=10^{-22}\,{\rm eV}$, with a characteristic strength of $A_a=$ 8, 32, and $128\,{\rm ns}$. Dashed and dotted lines mark $\mathrm{BF}^{\mathrm{Full}}_{\mathrm{Auto}}=1$ and $10$ as a reference.}
  \label{fig:supp_bf_ensemble}
\end{figure}

To validate the pipeline numerically, we present the results from one specific realization of random noise, SGWB with HD correlations and stochastic ALDM signals in Fig.~\ref{fig:mock_scan}. In statistics, we display in Fig.~\ref{fig:supp_bf_ensemble} the mock distributions of the Bayes factor $\ln {\rm BF}^{\rm Full}_{\rm Auto}$ for three signal scenarios at $\mdm=10^{-22}\,{\rm eV}$, with $\Adm=8$, 32, and $128\,{\rm ns}$ respectively. For each of them, we produce 100 independent samples using the package \texttt{pta\_replicator}~\cite{PTAReplicator}, injecting the signals by drawing the underlying Gaussian Axion field. Clearly, as the signal strength increases, the overall distribution shifts towards the positive side, with an increased median and variance. This outcome further highlights the role of $\ln {\rm BF}^{\rm Full}_{\rm Auto}$ and the pulsar cross-correlations in recognizing the real signals in data.

\subsection{Priors for SGWB Spectrum Index}

In the mock-data validation, we adopt a prior of $\gamma_{\mathrm{gw}} \in \mathcal{U}(3,7)$ for the SGWB power spectrum, which differs from the prior used in the real-data analysis, namely $\gamma_{\mathrm{gw}} \in \mathcal{U}(0,7)$. If the latter is applied to the mock data instead, the exclusion limits of $A_a$ in the low mass regime in Figs.~\ref{fig:mock_scan} and \ref{fig:supp_curn_scan} may become weaker, resulting in an upward shift of the curves. To understand this, let us assume that the injected mass is larger than the SGWB peak frequency. When $m_a$ is scanned across low-mass bins away from the injected mass signal, a broad prior $\gamma_{\mathrm{gw}} \in \mathcal{U}(0,7)$ allows the power-law SGWB to flatten, with $\gamma_{\mathrm{gw}} < 13/3$, to absorb the unmodeled high-frequency excess. Flattening the power law under-predicts the injected $\gamma_{\mathrm{gw}} = 13/3$ SGWB power at low frequencies, forcing the low-mass ALDM template to absorb the residual low-frequency SGWB power and thus shifting the $A_a$ upper limits upward.

\begin{figure}[!ht]
  \centering
  \includegraphics[width=0.7\textwidth]{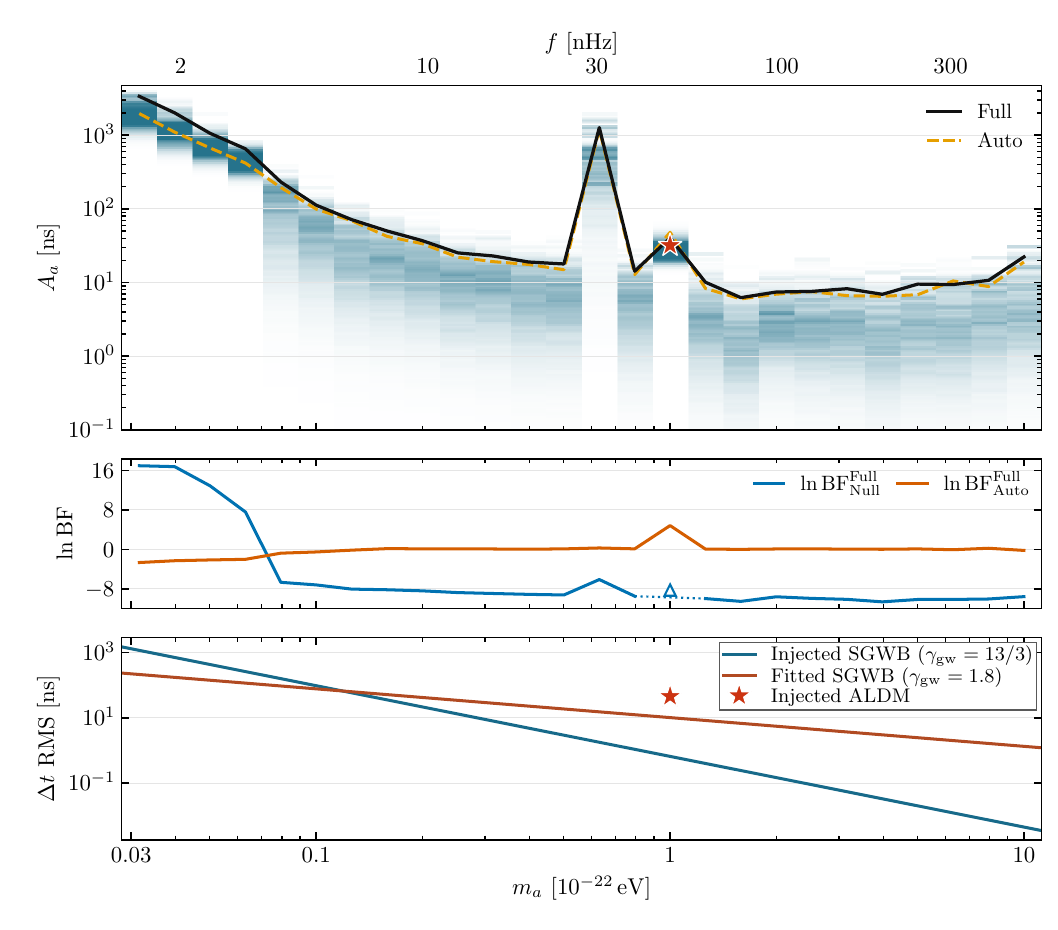}
  \caption{Same as the case with signal injection in Fig.~\ref{fig:mock_scan}, except that a uniform prior, $\gamma_{\mathrm{gw}} \in \mathcal{U}(0,7)$, is adopted for the SGWB power-law spectrum, and that the RMS of $\Delta t$ is compared between the injected-SGWB and fitted-SGWB scenarios.}
  \label{fig:supp_gw_crossover}
\end{figure}

We illustrate this subtlety explicitly in Fig.~\ref{fig:supp_gw_crossover}. The top panel shows that the limits on $A_a$ are indeed shifted upward for $m_a \lesssim 10^{-23}\,\mathrm{eV}$. Consistently, in the middle panel, $\ln {\rm BF}^{\rm Full}_{\rm Null}$ indicates a deviation from the null signal model while $\ln {\rm BF}^{\rm Full}_{\rm Auto}$ tells that the full-correlation signal is less favored by the mock data than the auto-correlation-only signal model, for the same $m_a$ regime. This also shows that the ALDM-induced cross-correlations, isolated via $\ln \mathrm{BF}^{\mathrm{Full}}_{\mathrm{Auto}}$, is capable of identifying when SGWB power is partially misinterpreted by the ALDM signal model. In the bottom panel, we compare the root-mean-square (RMS) timing residuals induced by the SGWB,
\begin{equation}
  \sigma_{\mathrm{gw}}(f) = \frac{A_{\mathrm{gw}}}{\sqrt{12\pi^2 T f_0^3}} \left(\frac{f}{f_0}\right)^{-\gamma_{\mathrm{gw}}/2}, \qquad f_0 = 1\,\mathrm{yr}^{-1},
\end{equation}
between the fitted and the actual cases. The fitted value $\gamma_{\mathrm{gw}} \simeq 1.8$ is obtained from the bin at $m_a = 0.8\times 10^{-23}\,\mathrm{eV}$, adjacent to the mass regime where the upward shift in the limits occurs. The curves with $\gamma_{\mathrm{gw}} \simeq 1.8$ and with the actual $\gamma_{\mathrm{gw}}$ value intersect near $m_a = 10^{-23}\,\mathrm{eV}$, thereby qualitatively explaining the upward shift of the $A_a$ limits. The RMS of the timing residuals induced by the ALDM signal is estimated using Eq.~\eqref{eq:Dtcorr2},
\begin{equation}
  \sigma_{a,p} = A_a \sqrt{2\left[1- g(y_{ep})\cos(2 m_a d_p)\right]} \sim \sqrt{2} A_a \, ,
\end{equation}
in the auto-correlation case with $\Delta t_{p,n;q,m} = 0$.

Adopting the prior $\gamma_{\mathrm{gw}} \in \mathcal{U}(3,7)$ in Fig.~\ref{fig:mock_scan} prevents the SGWB model from over-responding to the ALDM signal, which removes the upward deformation of the exclusion limits caused by a bias in the SGWB fit. Notably, this subtlety is not a concern for the PPTA DR3 dataset, since no potential signals have been observed and the prior $\gamma_{\mathrm{gw}} \in \mathcal{U}(0,7)$ thus remains well-behaved across the entire mass range.

\subsection{SGWB Covariance: HD Correlations versus CURN}

We take the SGWB covariance to be HD angular correlations~\cite{hellings1983upper} in these mock data analyses. For the DR3 data, its analyses are computationally more demanding, so we use CURN to model the SGWB instead. Specifically, we allow the SGWB terms for different pulsars to share a power-law spectrum, but its cross-pulsar covariance is set to zero. To validate this approximation, we compare its performance with that of the original HD SGWB modeling, using the same mock data samples as those for Fig.~\ref{fig:mock_scan}.

\begin{figure}[t]
  \centering
  \includegraphics[width=0.93\linewidth]{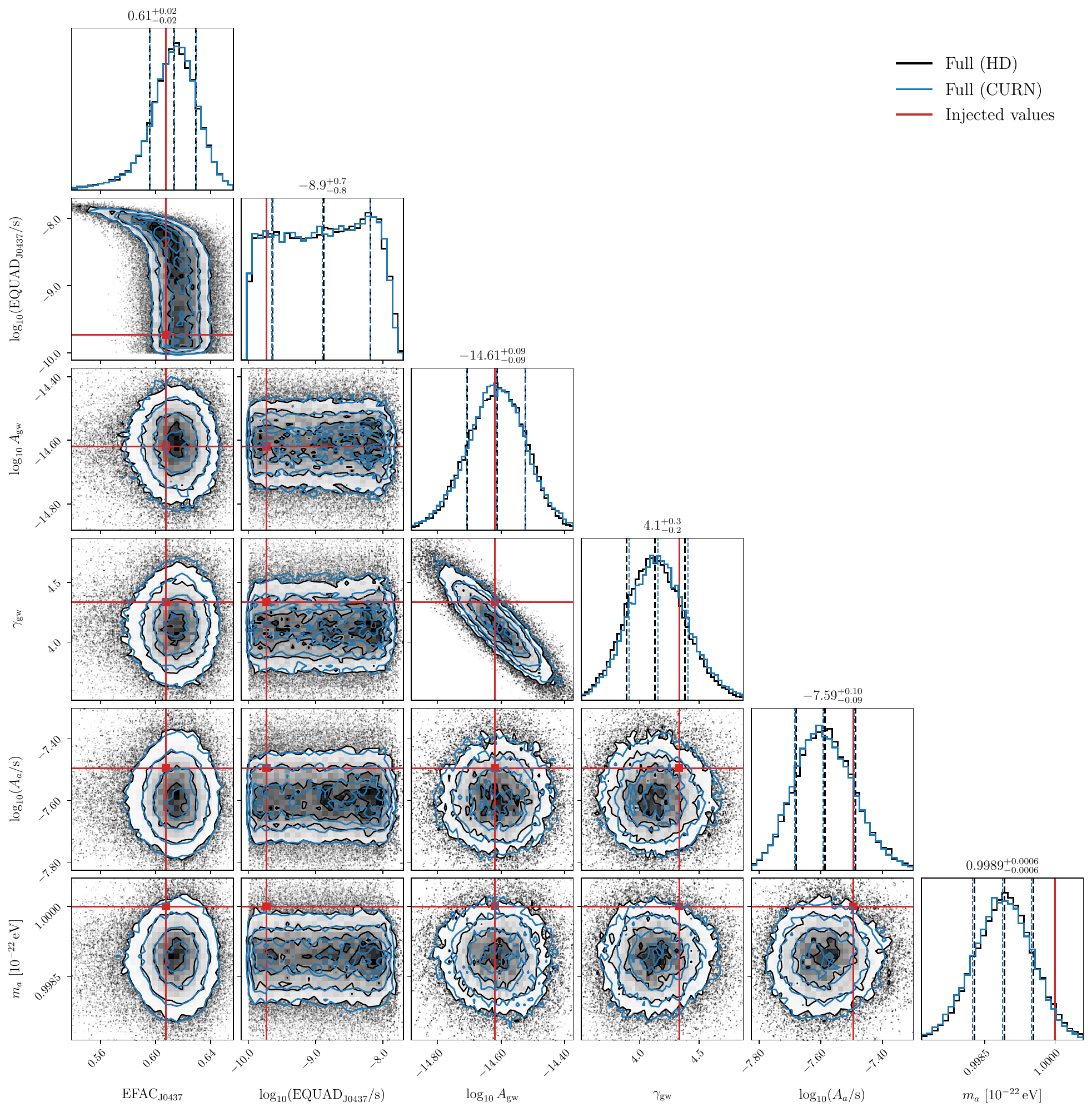}
  \caption{Posteriors recovered from the mock data for the J0437$-$4715 EFAC and EQUAD parameters, the SGWB amplitude and spectral index, and the ALDM amplitude and mass within the injection window of $m_a$. The full-correlation signal model is used throughout; the SGWB covariance is taken to be either HD (black) or CURN (blue). Red lines mark the benchmark parameter values, and dashed lines indicate the posterior median and its $1\sigma$ credible interval.}
  \label{fig:supp_hd_curn_corner}
\end{figure}

\begin{figure}[t]
  \centering
  \includegraphics[width=0.93\linewidth]{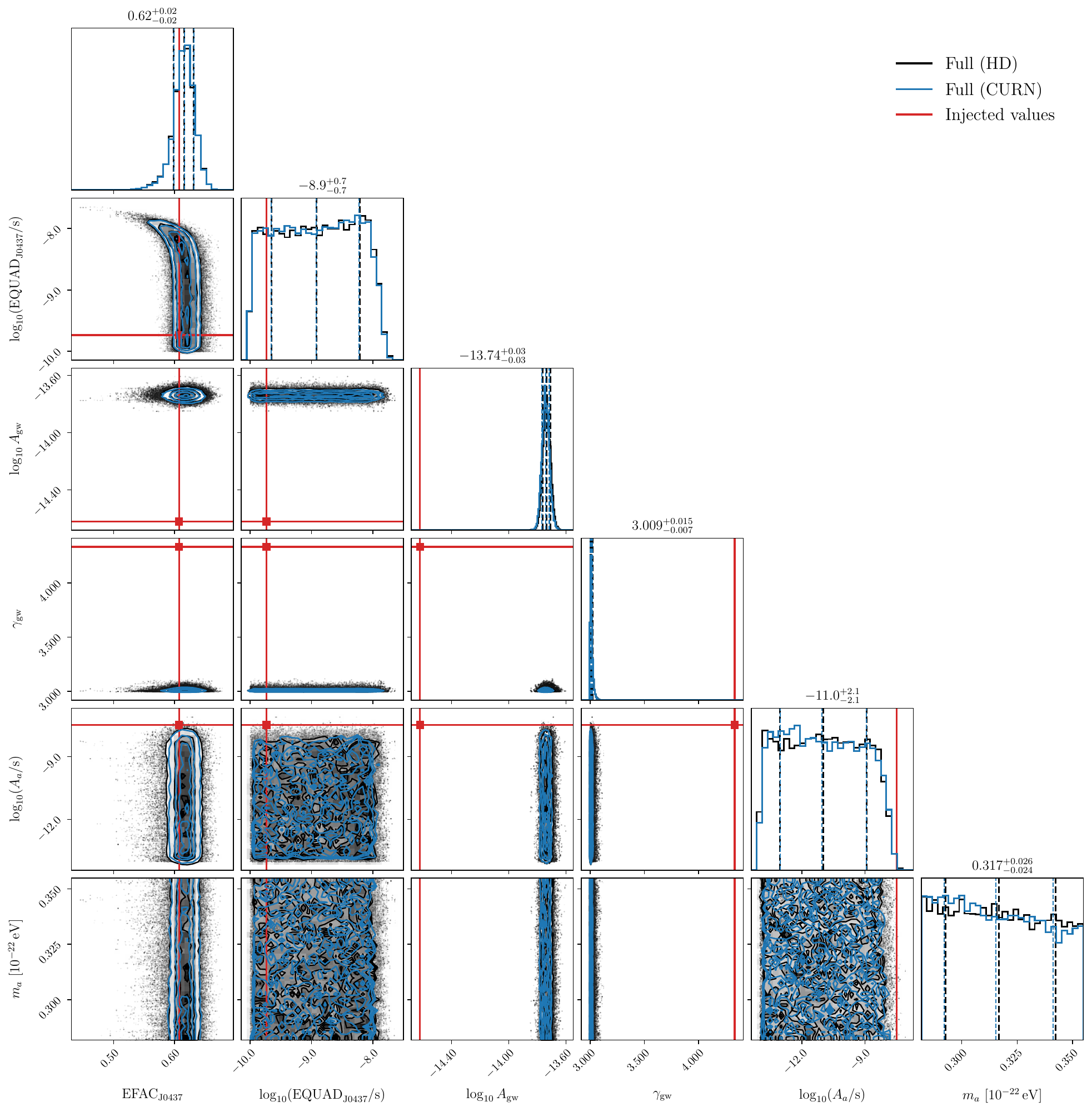}
  \caption{Same as Fig.~\ref{fig:supp_hd_curn_corner}, except that an off-injection bin of $m_a$, $-22.55\leq\log_{10}(m_a/{\rm eV})\leq-22.45$, is considered.}

  \label{fig:supp_hd_curn_corner_offinj}
\end{figure}

\begin{figure}[t]
  \centering
  \includegraphics[width=0.6\linewidth]{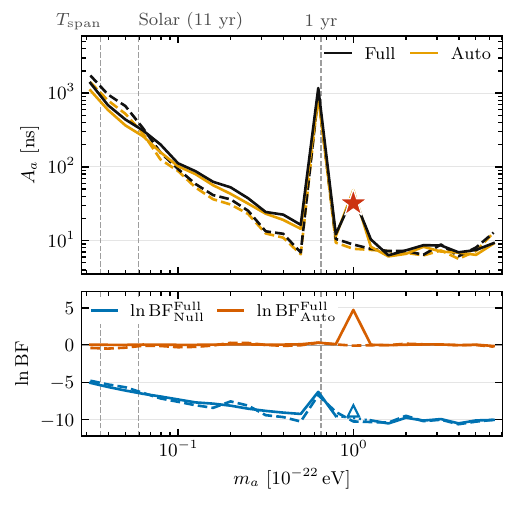}
  \caption{Same as Fig.~\ref{fig:mock_scan}, except that a CURN covariance is implemented for the SGWB in the analyses.}
  \label{fig:supp_curn_scan}
\end{figure}

Let us consider first the signal-injected mock dataset (solid curves in Fig.~\ref{fig:mock_scan}), where the SGWB is included with an amplitude $A_{\rm gw}=2.4\times10^{-15}$ at the reference frequency $f_0=1\,{\rm yr}^{-1}$, and a power index $\gamma_{\rm gw}=13/3$, while the ALDM signal is injected at $m_a=10^{-22}\,{\rm eV}$ with $\Adm=32\,{\rm ns}$. We demonstrate the posteriors of noise and signal parameters at the injection and off-injection windows of the ALDM mass, in Fig.~\ref{fig:supp_hd_curn_corner} and Fig.~\ref{fig:supp_hd_curn_corner_offinj}, respectively. Note that EFAC and EQUAD are sampled in the simplified mock datasets to test the joint recovery of white noise and signal, unlike in the subsequent real-data analysis. These two figures compare the performance of noise modeling with the HD and CURN SGWBs, showing a high similarity for all derived posteriors of noise and signal parameters between the two methods. Additionally, Fig.~\ref{fig:supp_hd_curn_corner} displays that in both cases the noise and signal models can be reconstructed with a high accuracy. These results provide strong support for our strategy of taking the CURN approximation for the SGWB in real-data analysis. This support is further reinforced by comparing Fig.~\ref{fig:mock_scan} with Fig.~\ref{fig:supp_curn_scan}, which indicates a similarity also for the profiles of both PTA constraints and Bayes factor curves obtained from the mock data samples, using the two SGWB modeling methods. Note that these tests only show that CURN adequately absorbs an SGWB background during ALDM searches; they in no way undermine the key role of the HD angular correlations in identifying the nature of an SGWB signal.

\section{Results with Log-Uniform Signal Prior}
\label{sec:supp_dr4}

\begin{figure}[htbp]
  \centering
  \includegraphics[width=0.6\linewidth]{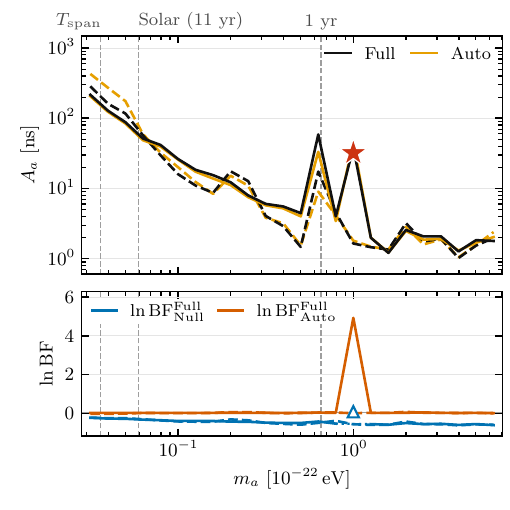}
  \caption{Same as Fig.~\ref{fig:mock_scan}, except that a log-uniform prior of $\log_{10}(A_a/\mathrm{s})\sim\mathcal U(-14,-4)$ is taken for both signal models. }
  \label{fig:supp_mock_hd_log_uniform}
\end{figure}

\begin{figure}[htbp]
  \centering
  \includegraphics[width=\textwidth]{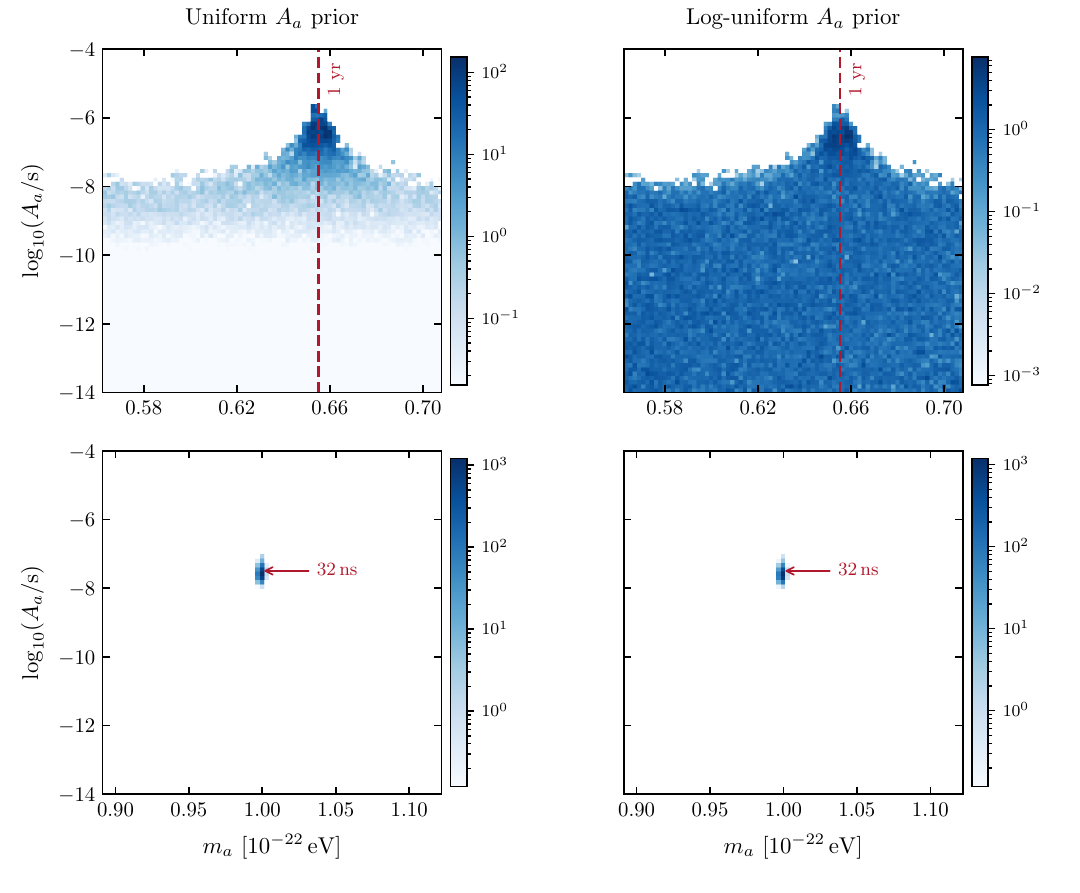}
  \caption{Joint amplitude-mass posteriors obtained from analyzing the signal-injected mock dataset of Fig.~\ref{fig:mock_scan}, with the full-correlation signal model. The columns present the analyses with uniform ({\it left}) and log-uniform ({\it right}) amplitude priors on $10^{-14}\leq\Adm/{\rm s}\leq10^{-4}$, and the rows correspond to the mass bins with one-year oscillation period  ({\it upper}) and the ALDM signal injection ({\it bottom}). Both priors yield a localized peak on the two mass bins in the exclusion limits, as shown in Fig.~\ref{fig:mock_scan} and Fig.~\ref{fig:supp_mock_hd_log_uniform}, respectively.}
  \label{fig:mock_annual_injection_joint}
\end{figure}

\begin{figure}[htbp]
  \centering
  \includegraphics[width=0.7\textwidth]{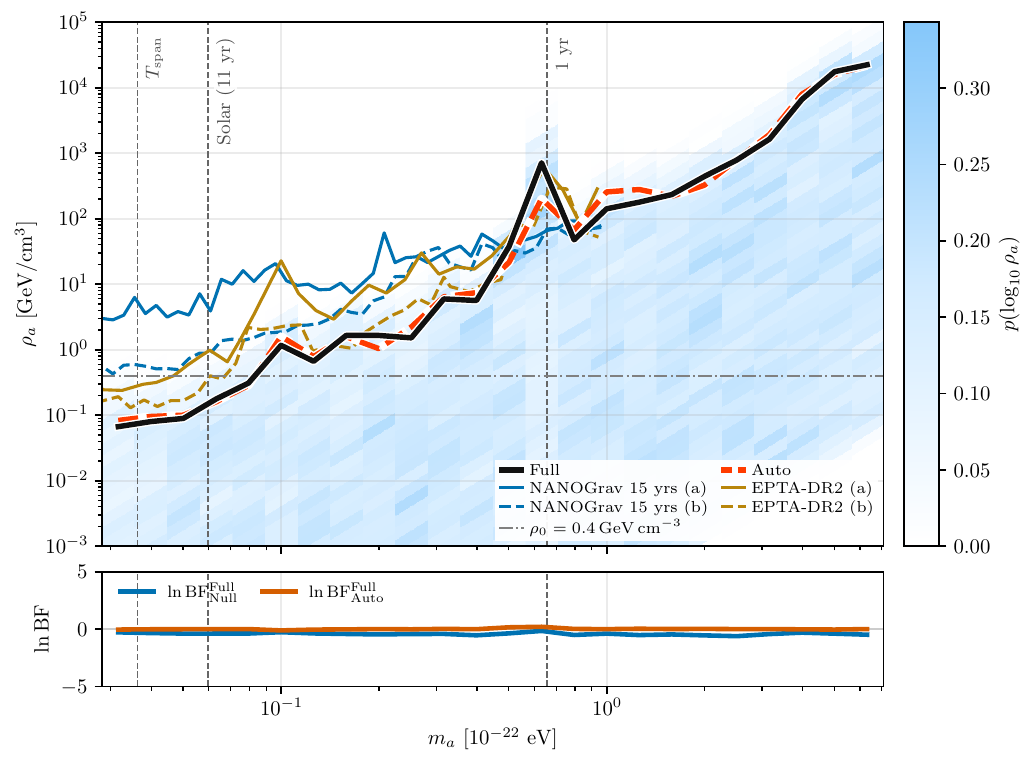}
  \caption{Same as in Fig.~\ref{fig:dr3_results}, except that a log-uniform prior of $\log_{10}(A_a/\mathrm{s})\sim\mathcal U(-14,-4)$ is taken for both signal models. The EPTA DR2 limits are from Ref.~\cite{EuropeanPulsarTimingArray:2023egv}, which uses the same log-uniform prior convention.}
  \label{fig:dr3_log_uniform}
\end{figure}

We show the mock PTA constraints on the ALDM amplitude and the Bayes factors for both auto-correlation-only and full-correlation signal models in Fig.~\ref{fig:supp_mock_hd_log_uniform}, adopting a log-uniform prior $\log_{10}(A_a/\mathrm{s}) \in \mathcal{U}(-14,-4)$. The curves are similar to those in Fig.~\ref{fig:mock_scan}, except that the peak at $m_a = 0.66\times10^{-22}\,\mathrm{eV}$ is lower and the response of $\ln\mathrm{BF}^{\mathrm{Full}}_{\mathrm{Null}}$ at the same mass is weaker. This is because the log-uniform prior weights the small-$A_a$ regime more strongly than the uniform prior, pushing the resulting limits downward and accordingly weakening the response of $\ln\mathrm{BF}^{\mathrm{Full}}_{\mathrm{Null}}$. Nevertheless, as in Fig.~\ref{fig:mock_scan}, both $\ln\mathrm{BF}^{\mathrm{Full}}_{\mathrm{Null}}$ and $\ln\mathrm{BF}^{\mathrm{Full}}_{\mathrm{Auto}}$ retain a strong response to the injected signal at $m_a = 10^{-22}\,\mathrm{eV}$.

For the full-correlation signal model, we compare in Fig.~\ref{fig:mock_annual_injection_joint} the joint amplitude--mass posteriors obtained from analyzing the same signal-injected mock dataset. Although the joint posterior is sensitive to the prior choice at the one-year peak, its profile changes only modestly in the mass bin containing the injected ALDM signal. Unlike the one-year peak, where the signal degeneracy with each pulsar's annual astrometric sky-position parameters in the timing model plays a role, a genuine signal in data pushes the signal-model parameters into the corresponding region so that the data can be explained. Therefore, both Bayes factors are expected to be robust against the choice of signal priors, for identifying the genuine signal.

With the same log-uniform signal prior, we present the local ALDM density constraints from PPTA DR3 and the associated Bayes factors $\ln\mathrm{BF}^{\mathrm{Full}}_{\mathrm{Null}}$ and $\ln\mathrm{BF}^{\mathrm{Full}}_{\mathrm{Auto}}$ in Fig.~\ref{fig:dr3_log_uniform}. As expected, the log-uniform signal prior yields stronger exclusion limits than the corresponding uniform-prior results. Over most of the mass range, these limits are also more stringent than those from NANOGrav 15 yr and EPTA DR2. Moreover, in the one-year mass region, $\ln\mathrm{BF}^{\mathrm{Full}}_{\mathrm{Null}}$ responds less strongly to the peak in the exclusion limits.  Together with $\ln\mathrm{BF}^{\mathrm{Full}}_{\mathrm{Auto}}$, this leaves two approximately flat curves across the scanned mass range.

\end{document}